\documentclass[aps,pra,twocolumn,superscriptaddress,floatfix,longbibliography,10pt]{revtex4-2}

\usepackage{amsmath,amssymb,graphicx,dsfont}
\usepackage[dvipsnames]{xcolor}
\usepackage{tikz}
\usetikzlibrary{decorations.pathreplacing}
\usepackage[colorlinks=true,allcolors=RoyalBlue]{hyperref}
\DeclareMathOperator{\Tr}{Tr}
\newcommand{\IFTUJ}{Instytut Fizyki Teoretycznej, Wydzia\l{} Fizyki, Astronomii i Informatyki Stosowanej,
Uniwersytet Jagiello\'nski, ulica \L{}ojasiewicza 11, PL-30-348 Krak\'ow, Poland}
\newcommand{\UW}{Faculty of Physics, University of Warsaw, ulica\ Pasteura 5,
02-093 Warsaw, Poland}

\newcommand{\bra}[1]{\langle #1|}
\newcommand{\ket}[1]{|#1 \rangle}
\newcommand{\ketbra}[2]{|#1\rangle\!\langle#2|}
\newcommand{\braket}[2]{\langle #1|#2\rangle}
\newcommand{\av}[1]{\langle #1 \rangle}
\newcommand{\modsq}[1]{| #1 |^2}

\newcommand{\Enq}{\mathcal E_{N}^{(\mathcal{Q})}}
\newcommand{\En}{\mathcal E_N}

\newcommand{\qn}{\mathcal{Q}_N}

\newcommand{\tr}[1]{{\rm Tr}[ #1 ]}

\begin{document}

\title{Ubiquitous many-body Bell correlations in a simple Ising model}

\author{Marcin P\l odzie\'n}\affiliation{\IFTUJ}\email{marcin.plodzien@uj.edu.pl}
\author{Jan Chwede\'nczuk}\affiliation{\UW}\email{jan.chwedenczuk@fuw.edu.pl}

\begin{abstract}
  Systems characterized by interactions that decay slowly with increasing inter-particle distance often exhibit correlations that encompass many particles.
  These many-body correlations are a valuable resource for future technologies, ranging from quantum simulations to ultra-precise metrology.
  In quantum bosonic gases, distance-independent all-to-all interactions are a natural phenomenon. This allows many-body Bell correlations to be dynamically generated in the one-axis twisting protocol.
  However, for spin-$1/2$ chains, which are promising platforms for a variety of quantum tasks, the interactions are typically shorter-range and often only connect the nearest neighbors.
  We demonstrate that short-range interactions are sufficient to generate many-body Bell correlations encompassing an extensive fraction of the total number of spins in a simple Ising chain.
  We identify the critical time at which these correlations first appear and demonstrate that the violation persists even at finite temperatures.
  We also examine how these results change as the range of interactions increases.
\end{abstract}

\maketitle

%=======================================================================
\section{Introduction}\label{sec:intro}
%=======================================================================
Quantum coherence and the triad of many-body non-classical correlations---entanglement~\cite{horodecki2009entanglement}, Einstein–Podolsky–Rosen (EPR) steering~\cite{uola2020steering}
and Bell nonlocality~\cite{bell,brunner2014bell}---are the resources for emerging quantum technologies.
Only Bell correlations, which  are the most difficult to detect, can be certified independently of the measurement apparatus.
The cost is that the corresponding witness is constructed by maximizing over the local measurement settings~\cite{Tura2014,schmied2016bell,Aloy2019,Baccari2019,Frerot_2023}.

This is already evident at the level of the two-body Clauser–Horne–Shimony–Holt (CHSH) Bell inequality~\cite{chsh}
\begin{align}
  \left|\mathrm E(a,b)+\mathrm E(a',b)-\mathrm E(a,b')+\mathrm E(a',b')\right|\leqslant2.
\end{align}
To maximize the left-hand side, the measurement directions for each of the two parties, $(a, a')$ and $(b, b')$, must be chosen properly, depending on the state
[here $\mathrm E(a,b)=\av{\hat\sigma_a^{(1)}\hat\sigma_b^{(2)}}$].

The two-body CHSH inequality is often tested using pairs of correlated photons emitted from a nonlinear medium in the parametric down-conversion process
~\cite{pdc1,pdc2,test1,test2,test3,test4,test5,test6}.
For larger systems, one-axis twisting (OAT) is a common procedure for generating scalable, many-body Bell correlations. In this process, a collection of $N$ spin-1/2 particles evolves from a polarized product
state
\begin{align}\label{eq.state.init}
    \ket{\psi(0)}=\bigotimes_{i=1}^N\ket{0}^{(i)}_x,
\end{align}
where $\ket{0}_x^{(i)}$ is the $+1$ eigenstate of the $i$-th spin's $\hat\sigma_x^{(i)}$ Pauli matrix.
Under all-to-all coupling, as represented by the Hamiltonian
\begin{align}\label{eq.ham.oat}
  \hat H_{\rm oat}=J\sum_{i>j=1}^N\hat\sigma_z^{(i)}\hat\sigma_z^{(j)},
\end{align}
where $J$ sets the energy scale (common to all pairs), the Greenberger–Horne–Zeilinger (GHZ) state
\begin{align}\label{eq.ghz}
    \ket\psi_{\rm ghz}=\frac1{\sqrt2}\left(\bigotimes_{i=1}^N\ket{0}^{(i)}_x+\bigotimes_{i=1}^N\ket{1}^{(i)}_x\right),
\end{align}
is achieved at the optimal time, up to local rotations and a relative phase. The superposition axis (here $x$) depends on the parity of $N$.

To certify the many-body Bell correlations in multi-qubit states, such as those generated by the OAT procedure, one can use the inequality in Ref.~\cite{zukowski2002bell},
which is equivalent to the full set of correlation-function Bell inequalities for $N$ parties with two dichotomic settings each.
However, evaluating it requires the full $N$-party correlation tensor and optimization over all local settings, which becomes impractical as $N$ grows.
As we will explain in Section~\ref{sec:corr}, a simpler method relies on the following
quantity~\cite{10.21468/SciPostPhysCore.5.2.025,spiny.milosz,PhysRevLett.126.210506,Plodzien2022,Plodzien2023short,Plodzien2026scalable,Plodzien2025probe,Plodzien2024stationary,Plodzien2024graph},
\begin{align}\label{eq.en}
  \Enq=\modsq{\av{\bigotimes_{i=1}^N\hat\sigma_+^{(i)}}}.
\end{align}
Here $\hat\sigma_+^{(i)}$ is the $i$-th spin's raising operator defined as
\begin{align}\label{eq.op.rise}
  \hat\sigma_+^{(i)}=\frac12\left(\hat\sigma_1^{(i)}+i\hat\sigma_2^{(i)}\right),
\end{align}
where $(1,2)$ are two orthogonal directions on the Bloch sphere. The average is calculated using either a pure or a mixed state of $N$ spins.

This correlator was developed for the purpose of detecting Bell correlations and EPR steering~\cite{cavalcanti2007bell,he2010bell,cavalcanti2011unified,Reid2012entanglement}.
It belongs to a family of many-body Bell inequalities as described in Ref.~\cite{zukowski2002bell}; the member used
here is that of Ref.~\cite{10.21468/SciPostPhysCore.5.2.025}. Other examples represent the Mermin~\cite{Mermin1981bringing,mermin1990extreme,Schmid2008discriminating} and the Ardehali
inequalities~\cite{ardehali1992bell}, some of which distinguish $W$ from GHZ states~\cite{Brunner2012testing}.
It can be accessed from a single element of the density matrix without the need for full tomography~\cite{garttner2017measuring,PhysRevLett.120.040402,PRXQuantum.2.010307}.
These related approaches certify entanglement without using all $N$-body correlations~\cite{Friis2018observation,Frerot2022unveiling}.

Bell correlations are detected by the correlator from Eq.~\eqref{eq.en} if $\Enq>2^{-N}$ and their strength increases as $\Enq$ grows.
Examining Eq.~\eqref{eq.op.rise} highlights the challenge of observing Bell correlations. The pair of directions (1,2) must be chosen at every spin so as to maximize $\Enq$, and for a generic state the optimal choice is not known.
For the GHZ state of Eq.~\eqref{eq.ghz}, with its clear symmetry, the choice is obvious~\cite{Plodzien2022,Plodzien2024GHZ}:
one should take a product of $N$ raising operators that connect $\ket0_x$ with $\ket1_x$, i.e.,
\begin{align}\label{eq.op.ghz}
  \hat\sigma_+^{(i)}=\ketbra01_x^{(i)}=\frac12\left(\hat\sigma_z^{(i)}-i\hat\sigma_y^{(i)}\right).
\end{align}
This gives $\Enq=\frac14$, which is the maximum value that the correlator~\eqref{eq.en} can attain.

In other scenarios, such as when interactions do not connect all particles identically [contrary to Eq.~\eqref{eq.ham.oat}],
it is not known a priori which directions (1, 2) should be chosen for the raising operator [Eq.~\eqref{eq.op.rise}].
By way of illustration, consider the finite-range analogue of the Hamiltonian~\eqref{eq.ham.oat}
\begin{align}\label{eq:H}
  \hat H=J\sum_{i>j=1}^N\hat\sigma_z^{(i)}\hat\sigma_z^{(j)}\Theta\left(r-d_{ij}\right),
\end{align}
where $r$ is the interaction range, $d_{ij}=|i-j|$ is the distance between the spins and $\Theta(\cdot)$ is the Heaviside step function
[with $\Theta(0)=1$].
When the state~\eqref{eq.state.init} evolves under~\eqref{eq:H} and the $N$ raising operators from Eq.~\eqref{eq.op.ghz} are used to calculate $\Enq$,
Bell correlations are observed starting from the critical range $r_{\rm crit}=4$~\cite{Plodzien2023short}.

In this work, we identify the optimal choice of $2N$ local measurement directions that define the raising operators in Eq.~\eqref{eq.en},
for which even nearest-neighbor interactions [i.e., $r=1$ in Eq.~\eqref{eq:H}] generate many-body Bell correlations whose violation grows linearly with $N$.
This result, expressed in the language of quantum circuits, means that a product initial state [see Eq.~\eqref{eq.state.init}] and a single layer of commuting two-body gates
$e^{-i\tau\hat\sigma_z^{(i)}\hat\sigma_z^{(i+1)}}$ are sufficient to create a system rich in highly nonclassical resources.
We extend this analysis to higher $r$'s and identify the optimal settings for each case.
We also apply the analysis to thermal mixtures, which often provide a more realistic representation of the initial state.
The analytical results were obtained using the transfer-matrix method and are corroborated by exact numerics in the full $2^N$-dimensional Hilbert space.

We consider both periodic and open boundary conditions, i.e.,
\begin{align}
  d_{ij}=
  \begin{cases}
    \ \ \min(|i-j|,N-|i-j|)&\mathrm{(periodic)}\\
    \ \ |i-j|&\mathrm{(open)}
  \end{cases}
\end{align}
and we set $\hbar=1$ throughout. Time
enters only through the dimensionless phase $\tau\equiv Jt$ and it carries no reference to $N$. Therefore, the times we report are protocol settings that need no recalibration when the chain is made longer.

A simple form of $\hat H$ from Eq.~\eqref{eq:H} implies that the propagator factorizes into commuting $ZZ$ phase
gates. There are $O(Nr)$ such gates, with each bulk spin participating in $2r$. An analog simulator applies them all at once, whereas a
circuit processor schedules them in depth $O(r)$, which is depth two for an open nearest-neighbor chain. Ising couplings are native to trapped
ions~\cite{Richerme_2014,Monroe2021} and to Rydberg arrays, where a dressed interaction can be made distance selective and so approximates a finite range
directly~\cite{Schine_2022,PhysRevLett.128.113602}. No platform achieves a hard cutoff with uniform $J$; the $r = 1$ results below correspond to a layer of controlled-phase gates and do not depend on it,
while the $r > 1$ curve is an idealization of a decaying interaction. Correlations are formed through the relative phases between branches, as in one-axis twisting, which is recovered by Eq.~\eqref{eq:H}
on the complete graph.

Bell inequalities tailored to graph states have been available for two decades~\cite{Guhne2005graph,Baccari2020scalable,Plodzien2024graph}. Up to
local rotations, Eq.~\eqref{eq:H} at $r=1$ prepares a linear cluster state at $\tau=\pi/4$.
At that phase no choice of local settings gives a positive density (Sec.~\ref{sec.r2}), so this correlator does not detect
the state those inequalities certify. The violation reported below occurs at a generic phase, at which the choice of local settings determines the sign of the density.

Section~\ref{sec:corr} is devoted to discussing the Bell correlator of Eq.~\eqref{eq.en}. In particular, Sec.~\ref{sec.ineq} derives the corresponding Bell inequality
and Sec.~\ref{sec.depth} shows that the degree to which it is violated provides information about the strength of many-body Bell correlations.
Section~\ref{sec:factorize} rewrites the correlator as a classical partition function.

Section~\ref{sec.transfer} shows how the Bell correlator can be analyzed efficiently when expressed in terms of the transfer matrix. The method is then applied to
evaluate $\Enq$ analytically for $r=1$, see Sec.~\ref{sec:results}, and to simplify the numerical analysis for $r\geqslant2$, see Sec.~\ref{sec.r2}. Next, in Sec.~\ref{sec.crit}
we calculate the $r$-dependent critical time at which the Bell inequality is violated. Finally, we extend the discussion to thermal states, see Sec.~\ref{sec:thermal}.
We conclude in Sec.~\ref{sec.conc} and the following Appendices present the detailed derivation of the main results.

Two qualifications apply throughout.
The maximization is carried out within a site-independent ansatz, so every density reported here is a lower bound and every critical time is an upper bound on the corresponding quantity optimized over all settings. This leaves the sign of the violation, and with it the central claim, unaffected. Since the Hamiltonian [see Eq.~\eqref{eq:H}] is diagonal,
the mechanism driving the build-up of Bell correlations is interference between branches of a superposition, as in the case of one-axis twisting.

%=======================================================================
\section{The many-body Bell correlator}\label{sec:corr}
%=======================================================================

In this section, we will discuss some of the main properties of the correlator $\Enq$ and reformulate the optimization problem in a way that is natural for both numerical and analytical calculations.

\subsection{The local hidden-variable bound}\label{sec.ineq}

Starting with two binary quantities, $x_i$ and $y_i$, which are measured at the $i$-th particle, we construct a complex number
\begin{align}\label{eq.com}
  z_+^{(i)}=\frac12\left(x_i+iy_i\right),
\end{align}
where the subscript ``$+$'' indicates that a specific choice of the sign between the real and imaginary parts has been made.
If the correlation between the outcomes of the measurements of $(x_i,y_i)$ for $N$  particles, defined as
\begin{align}\label{eq.en.gen}
  \En=\modsq{\av{\prod_{i=1}^Nz_+^{(i)}}},
\end{align}
is consistent with a local realistic theory, then the above mean is an average over a (possibly multivariate) hidden variable $\lambda$ with a corresponding probability $p(\lambda)$, i.e.,
\begin{align}\label{eq.en2}
  \En=\modsq{\int\!\!d\lambda\,p(\lambda)\,\prod_{i=1}^Nz_+^{(i)}(\lambda)}.
\end{align}
Using the Cauchy-Schwarz inequality for complex integrals and $\modsq{z_+^{(i)}}=1/2$, we obtain
\begin{align}\label{eq:lhv}
  \En\leqslant\int\!\!d\lambda\,p(\lambda)\,\prod_{i=1}^N\modsq{z_+^{(i)}(\lambda)}=2^{-N}.
\end{align}
Note that the above derivation does not assume that the parties are described by quantum mechanics. This means that the certificate is device-independent and constrains any local realistic theory, regardless of the measurement apparatus.
In order to adapt this correlator to quantum systems, one must replace the measurement results $x_i/y_i$ with the corresponding observables that yield binary outcomes. These are
the Pauli operators and the complex number from Eq.~\eqref{eq.com} becomes a raising operator as in Eq.~\eqref{eq.op.rise}.
The correlator from Eq.~\eqref{eq.en2} then transforms into the form of Eq.~\eqref{eq.en}, where the superscript $\mathcal Q$ stands for $\mathcal Q$uantum.
The maximal value of $\Enq$ is attained by the GHZ state as in Eq.~\eqref{eq.ghz}, for which the choice of directions as in Eq.~\eqref{eq.op.ghz} gives $\Enq=4^{-1}$.

Finally we note that if
\begin{align}
  \qn\equiv N+\log_2\Enq ,
\end{align}
the Bell inequality takes a particularly simple form, namely $\qn\leqslant0$. An intensive quantity
\begin{align}
  \beta\equiv\frac\qn N,
\end{align}
depicts the strength of Bell correlations per spin and will be used throughout the text. We write $\beta(\tau)$ when it is important to stress its dependence on the evolution time,
and $\beta$ alone for its maximum over $\tau$ and the settings, as in Eq.~\eqref{eq:betainf}, Fig.~\ref{fig:beta}(b) and Table~\ref{tab1}.

%=======================================================================

\subsection{Nonlocality depth}\label{sec.depth}

A positive $\qn$ certifies that the state is non-local and specifies how many parties must be non-local together. Suppose that the spins form $N/k$ groups, with each group containing $k$ particles.
The correlations between different groups are consistent with the  local hidden-variable model. In such case,
each group, described by quantum mechanics, can yield a correlator bounded by  $\mathcal{E}^{(\mathcal{Q})}_k\leqslant\tfrac14$, hence
$\Enq\leqslant4^{-N/k}$. This, in turn, means that
\begin{align}\label{eq:depth}
  \beta\leqslant1-\frac2k ,\qquad\text{i.e.}\qquad k\geqslant\frac{2}{1-\beta} .
\end{align}
Any $\beta>0$ therefore certifies depth $k\geqslant3$.  For instance three Bell pairs at $N=6$ give
$\beta=0$, and two three-spin GHZ states give $\beta=1/3$, which are the values the bound allows at $k=2$ and $k=3$.

%=======================================================================
\subsection{The correlator as a classical partition function}\label{sec:factorize}
%=======================================================================

\subsubsection{The evolved state}

The state from Eq.~\eqref{eq.state.init}, when subject to the evolution operator generated by the Hamiltonian~\eqref{eq:H} is
\begin{align}\label{eq:psit}
  \ket{\psi(\tau)}=\frac1{2^{\frac N2}}\sum_{\vec s}e^{-iE_{\vec s}\tau}\ket{\vec s}_z,
\end{align}
where the ket $\ket{\vec s}_z$ denotes a product of $N$ single-spin eigen-states of $\hat\sigma_z^{(i)}$, namely
\begin{align}
  \ket{\vec s}_z=\bigotimes_{i=1}^N\ket{s_i}_z,\ \ \ \hat\sigma^{(i)}_z\ket{s_i}_z=s_i\ket{s_i}_z
\end{align}
with $s_i=\pm1$, and we identify
\begin{align}
  \ket{s_i=+1}\equiv\ket{0},\ \ \  \ket{s_i=-1}\equiv\ket{1}.
\end{align}
The energies $E_{\vec s}$ then take the form
\begin{align}
  E_{\vec s}=\sum_{i>j=1}^Ns_is_j\Theta\left(r-d_{ij}\right).
\end{align}
In Eq.~\eqref{eq:psit}, the elements of the sum differ only by a phase, which is the sum of two-body terms. Therefore, any quantity built from this state is a sum of spin configurations of products of local weights, i.e. a classical partition function.

\subsubsection{Factorizing the operator}

The search for the optimal settings in Eq.~\eqref{eq.en} can be formulated as a maximization of $\Enq$ over local unitary operations, i.e.,
\begin{align}\label{eq:EN}
  \Enq=\max_{\mathcal U}\modsq{\av{\bigotimes_{i=1}^N\hat U_i^\dagger\hat\sigma_+^{(i)}\hat U_i}},
\end{align}
where $\mathcal U=\{\hat U_1\ldots\hat U_N\}$ denotes the set of $N$ unitary operators.
Hence the orientations of the raising operators can be fixed, for instance as
\begin{align}\label{eq.op.z}
  \hat\sigma_+^{(i)}=\ketbra01_z^{(i)}=\frac12\left(\hat\sigma_x^{(i)}+i\hat\sigma_y^{(i)}\right).
\end{align}
The settings in Eq.~\eqref{eq.op.ghz} can be obtained from~\eqref{eq.op.z} by taking $\hat U_i=e^{+i\frac\pi4\hat\sigma_y^{(i)}}$, up to a global phase.

In the Heisenberg picture we obtain
\begin{align}
  \hat U_i^\dagger\hat\sigma_+^{(i)}\hat U_i=\hat U_i^\dagger\ketbra01_z^{(i)}\hat U_i\equiv\ketbra{U^{(0)}_i}{U_i^{(1)}} ,
\end{align}
hence the $N$-body product inherits this structure,
\begin{align}\label{eq:rank1}
  \bigotimes_{i=1}^N\hat U_i^\dagger\hat\sigma_+^{(i)}\hat U_i=\bigotimes_{i=1}^N\ketbra{U^{(0)}_i}{U_i^{(1)}}\equiv\ket{U_0^{\otimes}}\bra{U_1^{\otimes}}.
\end{align}
In consequence, the expectation value in Eq.~\eqref{eq.en} splits
\begin{align}\label{eq:factor}
  \Enq=\modsq{\braket{U_0^{\otimes}}{\psi(\tau)}}\cdot\modsq{\braket{U_1^{\otimes}}{\psi(\tau)}}.
\end{align}
Each of the two terms is an overlap of the product state $\ket{U_{0/1}^{\otimes}}$ and the final state from Eq.~\eqref{eq:psit}.
The two terms are computed using the same method, but with different amplitudes.

The individual rotations that adjust the directions of the raising operators can be parametrized using just one  pair of the Euler angles each.
The third angle provides a global phase, which is neutralized by the moduli in Eq.~\eqref{eq:factor}.
Consequently, the two single-spin vectors can be expressed as
\begin{subequations}
  \begin{align}
    &\ket{U^{(0)}_i}=a^{(i)}_{+1}\ket{0^{(i)}}_z+a^{(i)}_{-1}\ket{1^{(i)}}_z\\
    &\ket{U^{(1)}_i}=b^{(i)}_{+1}\ket{0^{(i)}}_z+b^{(i)}_{-1}\ket{1^{(i)}}_z,
  \end{align}
\end{subequations}
where the coefficients are
\begin{align}\label{eq:amps}
  &a^{(i)}_{+1}=b^{(i)}_{-1}=\cos\frac{\theta_i}2,\quad a^{(i)}_{-1}=-b_{+1}^{(i)*}=e^{i\phi_i}\sin\frac{\theta_i}2.
\end{align}
The states $\ket{U^{(0)}_i}$ and $\ket{U^{(1)}_i}$ are the two eigenstates of $\vec n_i\cdot\hat{\vec\sigma}$ along the axis $\vec n_i=(\sin\theta_i\cos\phi_i,\sin\theta_i\sin\phi_i,\cos\theta_i)$, which is the axis whose two poles the rotated raising operator connects.
The overlaps from Eq.~\eqref{eq:factor} take a simple form
\begin{subequations}\label{eq:pf}
  \begin{align}
    &\braket{U_0^{\otimes}}{\psi(\tau)}=\frac1{2^{\frac N2}}\sum_{\vec s}\Big(\prod_{i=1}^N a^*_{s_i}\prod_{j<i}e^{-i\tau s_is_j\Theta\left(r-d_{ij}\right)}\Big)\, ,\\
    &\braket{U_1^{\otimes}}{\psi(\tau)}=\frac1{2^{\frac N2}}\sum_{\vec s}\Big(\prod_{i=1}^N b^*_{s_i}\prod_{j<i}e^{-i\tau s_is_j\Theta\left(r-d_{ij}\right)}\Big)\,.
  \end{align}
\end{subequations}
Thus each of Equations~\eqref{eq:pf} is  a partition function with one-body weights $a^*_{s_i}$ (or $b^*_{s_i}$) and two-body weights $e^{-i\tau s_is_j}$ on every bond within
range.

We take the settings to be the same at every site, $\theta_i=\theta$ and $\phi_i=\phi$. Maximizing the correlator over the site-independent settings
is an ansatz. Consequently, the weight of a configuration becomes a product of identical local factors, and the thermodynamic limit
reduces to a single spectral radius rather than a product over a unit cell. Since this ansatz restricts the maximization in Eq.~\eqref{eq:EN}, it sets a lower bound on $\Enq$.
 Whether this bound is saturated is tested numerically in Sec.~\ref{sec:obc}.

%=======================================================================
\section{Transfer matrix}\label{sec.transfer}
%=======================================================================

The sums over $\vec s$ in Eqs.~\eqref{eq:pf} run over $2^N$ configurations and cannot be evaluated term by term beyond short chains. However, every spin
couples to the nearest $2r$ particles. Therefore, the sum can be evaluated using a recursive ``walk'' along the chain, since only the advancing spins need to be remembered at each step.
The bookkeeping for one step is represented by a transfer matrix, $\mathbb{T}$. Its
two indices label the  stored spin variables before and after the step and its elements are the corresponding amplitudes. The configuration sum is then a
product of $N$ copies of $\mathbb{T}$, whose size $2^r\times2^r$ is set by the interaction range alone and does not grow with the chain. The length of the chain only enters as the power
to which the transfer matrix is raised, meaning that as $N$ approaches infinity, the largest eigenvalue governs this process and the thermodynamic limit requires no extrapolation.

We assign a site weight, $a^*_{s_k}$, to each spin, together with every bond that starts at it. This ensures that every factor of Eq.~\eqref{eq:pf} is used exactly once.
The sum over the spins forgotten at each step is then performed by matrix multiplication, and multiplying by $N$ such matrices gives us Eq.~\eqref{eq:pf}.

\subsection{The window construction}\label{sec:window}

Each spin is assigned $r$ bonds, those to its right, so its value must be retained until all of them have been accounted for. The object carried along the chain is a
\emph{window} of $r$ consecutive spins, $\sigma=(s_1,\ldots,s_r)$, and the transfer matrix acts on the $2^r$ states of that window. Advancing one step drops the leftmost spin and appends a new one on the right,
\begin{align}\label{eq:winstep}
  (s_1,s_2,\ldots,s_r)\;\longrightarrow\;(s_2,\ldots,s_r,s_{r+1}) ,
\end{align}
so every window has exactly \emph{two} successors, one for each value of the incoming spin, which we collect in the set $\mathcal{S}(\sigma)$.
The matrix is correspondingly sparse, with only $2^{r+1}$ of its $4^r$ entries nonzero.

A step is labeled by the pair of windows before and after it, which by Eq.~\eqref{eq:winstep} share their overlapping spins,
\begin{align}\label{eq:winpair}
  \sigma=(s_1,s_2,\ldots,s_r) ,\qquad\sigma'=(s_2,\ldots,s_r,s_{r+1}) ,
\end{align}
so that the $r+1$ spins $s_1,\ldots,s_{r+1}$ are fixed once $\sigma$ and $\sigma'$ are given: $s_1$ is the spin leaving the window, $s_2\ldots s_r$ are
common to both, and $s_{r+1}$ is the spin entering. The entry of $\mathbb{T}$ is the site factor of the departing spin together with all $r$ bonds assigned to
it, and it depends on $\sigma$ and $\sigma'$ only through those $r+1$ values,
\begin{align}\label{eq:Tgeneral}
  \mathbb{T}_{\sigma\sigma'}=a^*_{s_1}\,\exp\Big(-i\tau\sum_{d=1}^{r}s_1s_{1+d}\Big)\qquad\text{for }\sigma'\in\mathcal{S}(\sigma) ,
\end{align}
and zero otherwise. Each step removes the spin $s_1$ from the window and contributes its site weight $a^*_{s_1}$ together with the phases of its $r$ bonds to the right, $s_1s_{1+d}$ with $d=1,\dots,r$, so that the product of $N$ steps contains every site weight and every bond phase of Eq.~\eqref{eq:pf} exactly once. The overlap with $\ket{U_0^{\otimes}}$ uses this matrix with the weights $a^*_s$, denoted as $\mathbb{T}^{(a)}$, and the overlap with $\ket{U_1^{\otimes}}$ the same matrix with the weights $b^*_s$, denoted by $\mathbb{T}^{(b)}$.
For periodic chains we require $N>2r$ throughout, which is what makes that tally exact: the $Nr$ pairs $(k,k+d\bmod N)$, $d=1\ldots r$, are then all
distinct, whereas at $r=N/2$ the bond $(k,k+N/2)$ is reached from either end and $Nr$ double counts it. Open chains require only $N>r$. The condition fixes the
bond count and not the sparsity of the graph: at odd $N$ the circular distance saturates already at $r=(N-1)/2$, where every pair is coupled although $N>2r$ holds. The limit below is taken at fixed $r$.

Writing out the trace of the $N$-th power,
\begin{align}\label{eq:traceexpand}
  \Tr\,\mathbb{T}^{N}=\!\!\sum_{\sigma_1\ldots\sigma_N}\!\!\mathbb{T}_{\sigma_1\sigma_2}\mathbb{T}_{\sigma_2\sigma_3}\!\cdots\!\mathbb{T}_{\sigma_N\sigma_1} ,
\end{align}
each factor supplies one site weight and its bonds, so the product is a single term of Eq.~\eqref{eq:pf} containing every site and every bond once. The
summations performed by the matrix multiplications are the sum over configurations, and closing the product into a trace identifies site $N+1$ with site $1$, that is, imposes periodic boundaries. Hence
\begin{align}\label{eq:tracePBC}
  \braket{U_0^{\otimes}}{\psi(\tau)}=2^{-N/2}\,\Tr\big[(\mathbb{T}^{(a)})^{N}\big].
\end{align}
Combining Eq.~\eqref{eq:tracePBC} with the factorization~\eqref{eq:factor}, the correlator is
\begin{align}\label{eq:QNexact}
  \mathcal{Q}_N=-N+2\log_2\big|\Tr[(\mathbb{T}^{(a)})^{N}]\big|+2\log_2\big|\Tr[(\mathbb{T}^{(b)})^{N}]\big| ,
\end{align}
exactly, at every $N$ and every range, for a given choice of settings. It is evaluated in the thermodynamic limit below and maximized in Sec.~\ref{sec:reduce}.

At $r=1$ the window holds a single spin, as each couples only to its right neighbor, and Eq.~\eqref{eq:Tgeneral} reduces to
\begin{align}\label{eq:Tr1}
  \big[\mathbb{T}^{(a)}\big]_{s_k s_{k+1}}=a^*_{s_k}\,e^{-i\tau s_ks_{k+1}} ,
\end{align}
which with $s=\pm1$ (we write $a_0\equiv a_{+1}$, $a_1\equiv a_{-1}$) is the $2\times2$ matrix
\begin{align}\label{eq:Tr1matrix}
  \mathbb{T}^{(a)}\Big|_{r=1}=
  \begin{pmatrix}
    a_0^{*}e^{-i\tau} & a_0^{*}e^{+i\tau}\\[2pt]
    a_1^{*}e^{+i\tau} & a_1^{*}e^{-i\tau}
  \end{pmatrix} .
\end{align}
This is the case solved in closed form in Sec.~\ref{sec:reduce}.

\begin{figure}[t!]
  \includegraphics[width=\columnwidth]{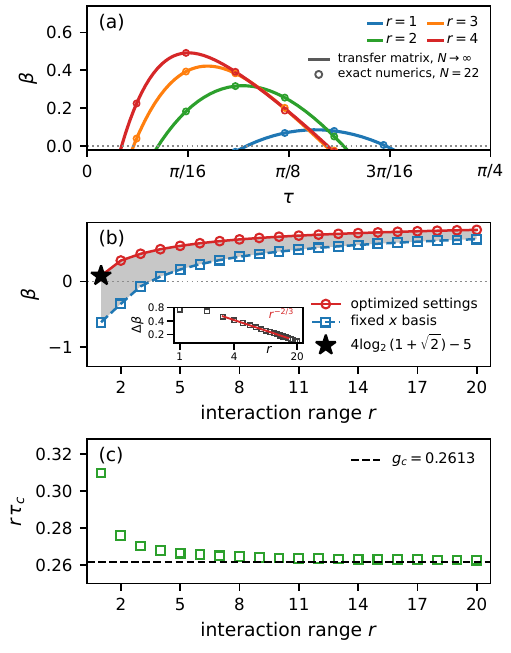}
  \caption{Bell-correlation density $\beta(\tau)$, maximized over the   settings. (a) $\beta$ against the coupling phase $\tau$ for
  $r=1$ to $4$; solid lines show the transfer matrix in the thermodynamic limit , and markers show exact numerics at $N=22$ under the same ansatz. Only the certified region $\beta>0$ is shown.
    (b) The maximum of $\beta$ over   $\tau$ against $r$: the circles are for the optimized settings, giving $\beta>0$ at every computed range;
    squares represent the choice of all raising operators along $x$. Here, $\beta_x$ crosses 0 between   $r=3$ and $r=4$.
    The star is the analytical formula for $r=1$,  see Eq.~\eqref{eq:betaexact}.
    The shaded band between the two curves is the  density lost by fixing the basis, $\Delta\beta=\beta-\beta_x$; the   inset shows it on logarithmic axes, with the power $r^{-2/3}$ for comparison.
    (c) The critical phase as $r\tau_c$, the dashed line its asymptote   $r\tau_c\to g_c$ of Eq.~\eqref{eq:kacgc}, the mean-field limit of App.~\ref{app:kac};
    the computed values approach it from above, reaching $r\tau_c=0.26250$ at $r=20$. Boundary conditions do not affect $\beta$ in the
    thermodynamic limit; the finite-$N$ markers in (a) are for a periodic ring. In (b) and (c) the ranges $r=17$ to $20$ were obtained with the settings
    optimized at the peak alone rather than over a full time grid, and validated against the stored values at $r=15$ and $16$.}
  \label{fig:beta}
\end{figure}

\subsection{Thermodynamic limit}\label{sec:obc}

Let $\mathbb{T}$ have a dominant eigenvalue $\lambda_{\max}$, namely such that $|\lambda_{\max}|>|\lambda_i|$ for $i\neq\max$. Then
\begin{align}
  \Tr\mathbb{T}^N=\sum_i\lambda_i^N =\lambda_{\max}^N\Big[1+\sum_{i\ne\max}\left(\frac{\lambda_i}{\lambda_{\max}}\right)^N\Big] ,
\end{align}
and provided $\lambda_{\max}$ is non-degenerate in modulus the bracket tends to unity exponentially fast with growing $N$. We write $\rho[\mathbb{T}]\equiv|\lambda_{\max}|$
for the spectral radius, and use the two notations interchangeably. Hence $\log_2|\Tr\mathbb{T}^N|=N\log_2|\lambda_{\max}|+O(1)$. The division of Eq.~\eqref{eq:QNexact} by $N$ gives
in the thermodynamic limit
\begin{align}\label{eq:betainf}
    \beta\ \geqslant\ \beta_{\rm unif}=\max_{\tau,\theta,\phi}\Big[&-1+2\log_2\big(\rho[\mathbb{T}^{(a)}]\,\rho[\mathbb{T}^{(b)}]\big)\Big] .
\end{align}
The pace at which finite chains approach the limit is set by the ratio between the leading eigenvalue $\lambda_{\max}\equiv\lambda_1$ and the subleading one, $\lambda_2$, namely
\begin{align}
  \xi\equiv\frac{1}{\ln|\lambda_1/\lambda_2|} .
  \label{eq:xi}
\end{align}
At $r=1$ and at the optimal settings of Eq.~\eqref{eq.cond.opt} the second eigenvalue follows from $\lambda_1\lambda_2=\det\mathbb{T}=-\sin^22\tau$ together with $|\lambda_1|=(1+\sqrt2)/2$, giving $|\lambda_2|=\tfrac12$.

For an open chain the trace is replaced by a contraction with boundary vectors,
\begin{align}
  \braket{U_0^{\otimes}}{\psi}=\frac1{2^{\frac N2}}\,v_L^{\!\top}\,\mathbb{T}^{\,N-r}\,v_R .
  \label{eq:obc}
\end{align}
The left vector is $v_L=\mathbf{1}$, since the first $N-r$ sites contribute their factors during the sweep, and no window state is preferred at the start. The right
vector closes the last window, which still depends on the $r$ remaining spins and the internal links between them, namely
\begin{align}
  [v_R]_{\sigma}=\Big(\prod_{k=1}^{r}a^*_{s_k}\Big)e^{-i\tau\!\!\sum\limits_{i>j=1}^r\!\! s_is_j} .
\end{align}

At $r=1$ the open chain approaches the thermodynamic density as $\beta-\mathcal{Q}_N/N\simeq0.57/N$, an ordinary surface correction, while a ring approaches it as $(\lambda_2/\lambda_1)^N$.

We have tested the site-independent ansatz of Eq.~\eqref{eq:betainf} in three ways: the full $2N$-angle maximization at $N\leqslant12$ (carried out at $r=1$ and $2$;
at larger $r$ only the two families below were tested); settings repeating with any period up to eight at $r=1$ and up to six at $r=2$; and independent settings at up to eight consecutive sites.
On periodic chains all three returned the uniform value within optimizer precision.
The optimum is not unique, since at $r=1$ a staggered choice with period two reproduces $\mathcal{Q}_N$ exactly at every even $N$.
We have not proved that no site-dependent choice yields a larger $\beta$, and beyond the tested ranges Eq.~\eqref{eq:betainf} is used as a bound.

%=======================================================================

\section{Results}\label{sec:results}

\subsection{Exact solution for nearest-neighbor coupling}\label{sec:reduce}

At $r=1$ the window holds a single spin and $\mathbb{T}$ is the $2\times2$ matrix of Eq.~\eqref{eq:Tr1matrix}, so the maximization of Eq.~\eqref{eq:betainf}
can be carried out analytically (App.~\ref{app:algebra}), giving the optimal settings
\begin{align}\label{eq.cond.opt}
  \tau^*\simeq0.14\,\pi,\ \ \ \theta^*=2\tau^*,\ \ \ \phi^*=\tfrac\pi2
\end{align}
and $|\lambda_{\max}|$$=\tfrac{1+\sqrt2}{2}$. Therefore the density of Bell correlations is
\begin{align}\label{eq:betaexact}
  \beta_{r=1}\ \geqslant\ \beta_{\rm unif}\ =\ 4\log_2\big(1+\sqrt2\big)-5\simeq0.086.
\end{align}
The raising operators are aligned along the optimal axis
\begin{align}
  \vec n^*=(0,\sin\theta^*,\cos\theta^*) ,
  \label{eq:settings}
\end{align}
with vanishing component along the polarization axis $x$, which by Eq.~\eqref{eq:baseline} of App.~\ref{app:sitedep} maximizes the single-site factor.

\subsection{Bell correlations for $r\geqslant2$}\label{sec.r2}

The construction of Sec.~\ref{sec:window} can be used to find the Bell correlation density $\beta$  at any interaction range.
The coupling of any single spin is described by a window operator which has a dimension of $2^r\times2^r$. Equation~\eqref{eq:betainf} still does not depend on $N$,
hence the thermodynamic limit can be reached by considering an eigenvalue problem for a matrix of a fixed size. However, since the
eigenproblem has no general analytical solution for $r\geqslant2$, the results presented in Sec.~\ref{sec:reduce} do not apply here and we are forced to
maximize Eq.~\eqref{eq:betainf} numerically.

The density grows most sharply when the range of interactions is  increased from $r=1$ to $r=2$, see Fig.~\ref{fig:beta}(b).
This first increment nearly quadruples the value of $\beta$. We have no analytic account of the size of that first step. Positivity of $\beta$ over the shortest ranges does not rest on this maximization alone, because App.~\ref{app:certify} bounds $\beta_{\rm unif}$ from below by a finite computation at prescribed settings, and that bound is positive for $r\leqslant10$. At the cluster-state phase $\tau=\pi/4$, by contrast, the density is negative at every range computed, $\beta(\pi/4)=-0.457$, $-0.373$, $-0.347$ and $-0.336$ at $r=1$ to $4$. At $r=1$ this holds for every choice of settings, since up to local rotations the state at $\tau=\pi/4$ is the linear cluster state, whose overlap with any product state is at most $2^{-\lfloor N/2\rfloor}$~\cite{Markham2007}. Applied to both factors of Eq.~\eqref{eq:factor}, this bound gives $\mathcal{Q}_N\leqslant N-2\lfloor N/2\rfloor$.
Within the site-independent ansatz, the smallest computed range sufficient to reach a given density can be read off Fig.~\ref{fig:beta}(b). The computed curve $\beta_{\rm unif}(r)$ is monotone over $1\leqslant r\leqslant20$, and the corresponding range is
\begin{equation}
  r_{\min}^{\rm unif}(\beta)=\min\{\,r\in\{1,\ldots,20\}:\beta_{\rm unif}(r)\geqslant\beta\,\}.
  \label{eq:rmin}
\end{equation}
Taking the density of Bell correlations generated by the all-to-all coupling ($\beta_{\rm a2a}=1$, App.~\ref{app:alltoall})  as a reference, we obtain the smallest computed ranges sufficient within this ansatz to reach a given fraction, as shown in
Table~\ref{tab1}.
\begin{table}[t!]
  \centering
  \begin{tabular}{|c| c |}
    \hline
    fraction of $\beta_{a2a}$ &  $r_{\min}^{\rm unif}$ \\ [0.5ex]
    \hline\hline
    0.33 & 3  \\
    0.50 & 5  \\
    0.70 & 12 \\
    0.75 & 16 \\
    0.78 & 19  \\ [1ex]
    \hline
  \end{tabular}
  \caption{The smallest computed range sufficient, within the site-independent ansatz, to reach a given fraction of the all-to-all Bell-correlation density $\beta_{a2a}$.
    Each value is read from the computed curve $\beta(r)$, which is monotone for $r\in[1,20]$, with no extrapolation.}\label{tab1}
\end{table}

These densities fix the nonlocality depth of Eq.~\eqref{eq:depth}. It is $k\geqslant3$ at $r=1$, rising to $4$ at $r=3$, $5$ at $r=5$, $6$ at $r=7$ and $9$ at $r=16$.
Since $k$ diverges only as $\beta\to1$, and $\beta$ stays below unity at every computed fixed range, the certified depth grows slowly with $r$ and remains finite there.

With all raising operators along $x$, the setting of Ref.~\cite{Plodzien2023short}, the density is negative at short range and becomes positive only from $r=4$ [squares in Fig.~\ref{fig:beta}(b)]. At $r=1$ it follows analytically from the transfer matrix (App.~\ref{app:xbasis}), $\beta_x=1+\log_2(\sin\tau\cos^3\tau)$, which is negative at every $\tau$. Optimized settings give a positive density at every range, and the density lost by fixing the basis, $\Delta\beta=\beta-\beta_x$, decreases approximately as $r^{-2/3}$ [inset of Fig.~\ref{fig:beta}(b)], so the fixed basis approaches the optimum only at long range.

\subsection{Critical time}\label{sec.crit}

The critical time $\tau_c$ is the smallest $\tau>0$ at which the Bell correlations are witnessed in Eq.~\eqref{eq:EN}. We compute $\tau_c$ in the thermodynamic limit from Eq.~\eqref{eq:betainf}, and Fig.~\ref{fig:beta}(c) shows that $r\tau_c$ tends to a constant at large $r$.
The short-time approximation of Eq.~\eqref{eq:pf}, discussed in detail in App.~\ref{app.critic}, gives, at $\phi=\pi/2$, the leading term of the correlation density
\begin{equation}
  \beta(\tau)=-1+\frac{4}{\ln2}\,r\sin2\theta\;\tau+O(\tau^2) .
  \label{eq:rate}
\end{equation}
The initial slope is proportional to $r$, suggesting a critical-time
scale proportional to $1/r$. Setting the linear approximation in
Eq.~\eqref{eq:rate} to zero at $\sin2\theta=1$ gives
$\tau_{\rm lin}=\ln2/(4r)$. At $r=1$, this estimate is $0.173$, while
the numerical critical time is $\tau_c=0.310$. The angular factor $\sin2\theta$ is maximal at $\theta=\pi/4$, which is therefore the setting selected as $\tau\to0$, whereas at the optimum
the polar angle is $\theta^*=2\tau^*$, which holds only at $r=1$.

The $n$-th order of the short-time expansion of App.~\ref{app.critic} scales as $(r\tau)^n$, so at $\tau\sim1/r$ the higher orders are not small and the constant $r\tau_c$ requires all of them
to be accounted for. 
For fixed neighbors, the interaction rotates each spin about the $z$ axis by the angle $4r\tau m_i$, where $m_i$ is the mean of the spins of its $2r$ neighbors, so the rotation is proportional to the coupling per spin, $g\equiv r\tau$. Different spins experience different, partly overlapping neighborhoods. 
When the neighborhood magnetization is approximated by one value uniform along the chain, the phase of every configuration depends only on its magnetization, and a Gaussian integral over an auxiliary variable $x$ decouples the spins (App.~\ref{app:kac}). The overlap of Eq.~\eqref{eq:pf} becomes an integral $\int dx\,e^{NF(x)}$, in which $F$ is $igx^2$ plus the logarithm of a single-spin sum with the weights $a^*_se^{-2igxs}$. For large $N$ the integral is dominated by a saddle point $x^*$ of $F$ in the complex plane, at which $x^*$ equals the mean spin in the field of its neighbors, a complex counterpart of the mean-field self-consistency condition. The density is then
\begin{equation}
  \beta=-1+\frac4{\ln2}\,{\rm Re}\,F(x^*) ,
  \label{eq:betakac}
\end{equation}
which depends on $\tau$ and $r$ only through $g$. The maximum of Eq.~\eqref{eq:betakac} over $\theta$ reaches zero at the coupling $g_c$, with the optimal polar angle $\theta=0.953$, which fixes the asymptotic critical time
\begin{equation}
  r\tau_c\ \xrightarrow{\ r\to\infty\ }\ g_c=0.2613 .
  \label{eq:kacgc}
\end{equation}
The transfer-matrix values of Fig.~\ref{fig:beta}(c) approach this asymptote with corrections of order $1/r$.

\section{Finite-temperature effects}\label{sec:thermal}

\begin{figure}[!t]
  \includegraphics[width=\columnwidth]{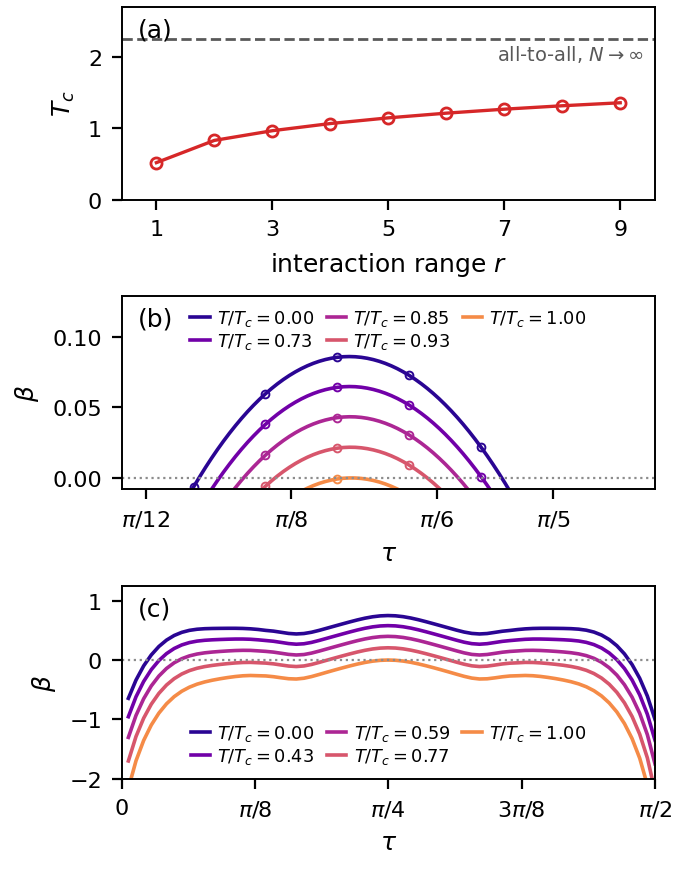}
  \caption{Finite-temperature effects.
  (a) Critical temperature $T_c$ against interaction range, by bisection on
  Eq.~\eqref{eq:betathermal}; the critical polarization $p=\kappa_T$ falls from $0.958$
  at $r=1$ to $0.626$ at $r=9$. The dashed line is the complete graph in the
  same limit of infinitely many spins, obtained in
  Appendix~\ref{app:alltoall} analytically, with $T_c=2.269185314\ldots$. (b) Density against
  the coupling phase at $r=1$; solid lines the transfer matrix in the
  thermodynamic limit, and markers show exact numerics at $N=14$. The $T=0$ curve
  is that of Fig.~\ref{fig:beta}(a), enlarged. (c) The same on the complete
  graph at $N=8$, from the full $2^N$ density matrix, for temperatures between zero and the critical temperature at that $N$, at which the maximum just touches zero.}
  \label{fig:thermal}
\end{figure}

We now extend the analysis to chains prepared at finite temperature~\cite{fadel2018bell,PhysRevA.99.062115,Hamza2024}. The polarized product state is the ground state of
$\hat H_x=-\sum_k\hat\sigma_x^{(k)}$. Its thermal state at temperature $T$ ($k_B=1$), with $\kappa_T=\tanh(1/T)$,
\begin{align}\label{eq:thermal}
  \hat\varrho_0=\frac{e^{-\hat H_x/T}}{\tr{e^{-\hat H_x/T}}}=\bigotimes_{k=1}^N\frac12\left(\hat{\mathds1}+\kappa_T\,\hat\sigma_x^{(k)}\right),
\end{align}
interpolates between $\ket{+x}^{\otimes N}$ at $T=0$ and the maximally mixed
state at high temperature.
The Bell correlator from Eq.~\eqref{eq:EN} now reads
\begin{align}\label{eq:ENmixed}
    \Enq =\max_{\mathcal U}\modsq{\tr{\hat\varrho(\tau)\bigotimes_{k=1}^N \hat U_k^\dagger\hat\sigma_+^{(k)}\hat U_k}},
\end{align}
where $\hat\varrho(\tau)$ is the density matrix~\eqref{eq:thermal} evolving according to~\eqref{eq:H}.

Since the measurement is represented by a rank one operator, see Eq.~\eqref{eq:rank1}, the trace is expressed by a single matrix element
$\alpha\equiv\bra{U_1^{\otimes}}\hat\varrho(\tau)\ket{U_0^{\otimes}}$. Inserting the computational basis on either side and using the matrix elements of Eq.~\eqref{eq:thermal},
\begin{align}\label{eq:ENthermalsum}
  \alpha=\frac1{2^N}\sum_{\vec s,\vec s\,'}e^{-i\tau(E_{\vec s}-E_{\vec s\,'})}\left(\prod_{k=1}^N\kappa_T^{1-\delta_{s_ks'_k}}b^*_{s_k}a_{s'_k}\right).
\end{align}
The factor $\kappa_T^{1-\delta_{s_ks'_k}}$ couples the two sums (that are independent for a pure state), so the window  carried along the chain now contains $r$ consecutive \emph{pairs}, one spin from each replica,
\begin{align}\label{eq:pairwin}
  \Sigma=\big((s_1,s'_1),\ldots,(s_r,s'_r)\big) ,
\end{align}
and the transfer matrix acts on its $4^r$ states. The pair that leaves the window contributes the site factor of each replica together with the weight $\kappa_T$
(when the two replicas differ) and unity (when they are equal),
\begin{align}\label{eq:pairweight}
  w(s,s')=\frac12\,b^*_{s}\,a^{\phantom{*}}_{s'}\times
  \begin{cases}
    1 , & s=s' ,\\[2pt]
    \kappa_T , & s\neq s' ,
  \end{cases}
\end{align}
and each replica contributes its own bonds, with opposite signs of $\tau$ because the two overlaps are conjugate,
\begin{align}\label{eq:M2}
  \mathbb{M}_{\Sigma\Sigma'}=w(s_1,s'_1)\,e^{-i\tau \sum_{d=1}^{r}(s_1s_{1+d}-s'_1s'_{1+d})}.
\end{align}
The bond counting is unchanged, while the boundary vectors now close both replicas together. Because the two overlaps no longer factorize, the density follows from
a single spectral radius,
\begin{align}\label{eq:betathermal}
  \beta\ \geqslant\ \max_{\tau,\theta,\phi}\big[1+2\log_2\rho[\mathbb{M}]\big] ,
\end{align}
in place of the product of two in Eq.~\eqref{eq:betainf}. The settings are again taken site independent, so this is again a lower bound and the critical
temperature below is correspondingly a lower estimate. However, we numerically verified that dropping this restriction at $N=6$ and $r=1$ returns the uniform value with vanishing gain at
every polarization tested.

At $T=0$ the replicas decouple, $w(s,s')=\frac12b^*_sa_{s'}$  so that $\mathbb{M}=\tfrac12\,\mathbb{T}^{(b)}\otimes(\mathbb{T}^{(a)})^*$ and
$\rho[\mathbb{M}]=\tfrac12\rho[\mathbb{T}^{(a)}]\rho[\mathbb{T}^{(b)}]$, which brings us back to Eq.~\eqref{eq:betainf}. For $r=1$, finite temperature multiplies the zero-temperature determinant by $\kappa_T^2$ at fixed evolution time and measurement settings,
$\det\mathbb{M}(T)=\kappa_T^2\det\mathbb{M}(0)$.
For $r=1$, write $\mathbb{M}=D_w(\mathbb{B}\otimes\mathbb{B}^*)$, with $D_w={\rm diag}[w(s,s')]$ and $\mathbb{B}_{ss'}=e^{-i\tau ss'}$.
At $\phi=\pi/2$, evaluating the determinants of these two factors gives (App.~\ref{app:thermaldet})
\begin{align}\label{eq:detM}
  \det\mathbb{M}=\frac{1}{16}\,\kappa_T^{2}\,\big(\sin\theta\,\sin2\tau\big)^{4}.
\end{align}
Forming $\mathbb{M}^N$ explicitly would cost $O(64^r\log N)$, but the density needs
only the leading eigenvalue: the successor rule leaves four nonzero entries per row, so a matrix--vector product costs $O(4^r)$. We have checked the construction against an exact evaluation in the full $2^N$-dimensional Hilbert space, without any transfer matrix: the thermal state~\eqref{eq:thermal} is evolved exactly with the propagator $e^{-i\tau\hat H}$, which is diagonal in the $\hat\sigma_z$ basis, and the matrix element $\alpha$ is computed directly from Eq.~\eqref{eq:ENthermalsum}. Comparing it with $\Tr\,\mathbb{M}^N$ at the same finite $N$ (periodic chains with $(N,r)=(6,1)$, $(8,2)$, $(9,3)$, three temperatures each), the two agree to machine precision.

As the temperature grows and the initial state becomes less polarized, the whole curve $\beta(\tau)$ drops, signaling diminishing Bell correlations.
Its overall  shape remains unchanged, however, with a single pronounced maximum [Fig.~\ref{fig:thermal}(b)]. The critical temperature $T_c$ is
defined as the temperature at which the violation disappears. $T_c$ is the lowest for $r=1$, so the nearest-neighbor protocol is the most demanding and least tolerant
to non-vanishing thermal fluctuations.
Figure~\ref{fig:thermal}(a)
shows that $T_c$ rises with $r$, from $0.519$ at $r=1$ to $1.362$ at $r=9$, and with it the tolerated depolarization.
The polarization threshold within the site-independent ansatz, $p=\frac1N\sum_k\av{\hat\sigma_x^{(k)}}$, falls from $p=0.958$ to $p=0.626$ over the same range. Each
additional neighbor adds bonds per spin, which raises $\beta$ at $T=0$ and so leaves more margin to be spent on the thermal reduction of the weights in
Eq.~\eqref{eq:pairweight} before the maximum of $\beta(\tau)$ falls to zero.

For the all-to-all coupling, the critical temperature can be obtained exactly. At even $N$, the uniform $x$-basis settings at $\tau=\pi/4$ attain the
maximum coherence allowed by the eigenvalues of the initial thermal state (App.~\ref{app:alltoall}). The resulting optimized density in the thermodynamic limit $N\to\infty$ along even sizes is
\begin{equation}
  \beta_{\rm a2a}(T)=1+2\log_2\!\left(\frac{1+\kappa_T}{2}\right).
  \label{eq:completebetathermalmain}
\end{equation}
Setting this expression to zero gives the critical polarization $\kappa_c=\sqrt2-1$ and, using $\kappa_T=\tanh(1/T)$,
\begin{align}
  T_c^{\rm a2a}
  &=\frac{1}{\operatorname{artanh}(\sqrt2-1)}\nonumber\\
  &=\frac{2}{\ln(1+\sqrt2)}=2.269185314\ldots .
  \label{eq:completeTcexact}
\end{align}
This value coincides algebraically with Onsager's critical temperature for the two-dimensional
classical square-lattice Ising model, $k_BT_c/J=2/\ln(1+\sqrt2)$~\cite{PhysRev.60.252,PhysRev.60.263,PhysRev.65.117}, where $J$ is the classical nearest-neighbor coupling.

\section{Conclusions}\label{sec.conc}
%=======================================================================
We have shown that a product state and a single layer of nearest-neighbor $ZZ$ gates generate a state that violates a many-body Bell inequality.
Extensive many-body Bell correlations therefore require neither an engineered resource state nor a graph in which the number of couplings per spin grows with $N$.
The maximization that defines the correlator can itself be carried out in closed form at nearest-neighbor coupling, within site-independent settings.
Adapting the measurement directions to the state generated by the dynamics reveals Bell correlations at every interaction range studied, including nearest-neighbor coupling. A fixed measurement basis can miss these correlations.

Bell correlations survive partial depolarization of the initial state.
Longer-range interactions generate stronger Bell correlations, allowing the protocol to tolerate greater depolarization.

Ising couplings are native to current quantum simulators and processors, where a single layer of commuting $ZZ$ gates is available. What is certified depends
on the measurement as much as on the state, so a basis fixed in advance can return a false negative. Re-examining other short-range protocols with the
settings optimized may reveal further extensive resources.
\begin{acknowledgments}
  J.C. acknowledges the support by the National Science Center, Poland, within the QuantERA III Programme that has received funding from the European Union’s Horizon 2020
  research and innovation programme under Grant Agreement No 101017733, Project No. 2025/07/Y/ST2/00225.
\end{acknowledgments}

\section*{Data availability}

The code that reproduces all analytical and numerical results of this work, including a notebook with every derivation and its numerical verification, is openly available at \url{https://github.com/MarcinPlodzien/ising-chain-bell-correlations}~\cite{isingbellcode}.

\appendix
%=======================================================================
\section{Reduction of the nearest-neighbor maximization}\label{app:algebra}

This appendix carries out the steps outlined in Sec.~\ref{sec:reduce},
which take the $r=1$ maximization from two angles and a time to a single
variable. We parametrize the measurement as in Eq.~\eqref{eq:amps}. Both diagonal entries of
Eq.~\eqref{eq:Tr1matrix} carry $e^{-i\tau}$, so
\begin{equation}
  \Tr\mathbb{T}^{(a)}=a_0^*e^{-i\tau}+a_1^*e^{-i\tau}=(a_0^*+a_1^*)e^{-i\tau} ,
  \label{eq:trTa}
\end{equation}
and the determinant is
\begin{equation}
  \begin{split}
    \det\mathbb{T}^{(a)}
      &=a_0^*e^{-i\tau}a_1^*e^{-i\tau}-a_0^*e^{+i\tau}a_1^*e^{+i\tau}\\
      &=a_0^*a_1^*\big(e^{-2i\tau}-e^{+2i\tau}\big)
       =-2i\,a_0^*a_1^*\sin2\tau .
  \end{split}
  \label{eq:detTa}
\end{equation}
A $2\times2$ matrix is fixed, as far as its spectrum is concerned, by its trace
and determinant alone, so Eqs.~\eqref{eq:trTa} and~\eqref{eq:detTa} already
contain the whole optimization problem.

\emph{Reflection $\phi\leftrightarrow\pi-\phi$.}---This symmetry constrains the azimuth. With $c_\theta\equiv\cos\frac\theta2$ and $s_\theta\equiv\sin\frac\theta2$, under $\phi\leftrightarrow\pi-\phi$ one has
$e^{-i\phi}\leftrightarrow-e^{+i\phi}$, hence
\begin{equation}
  \big(a_0^*,a_1^*\big)=\big(c_\theta,\,e^{-i\phi}s_\theta\big)
  \;\longrightarrow\;\big(c_\theta,\,-e^{i\phi}s_\theta\big)
  =\big(b_1^*,\,b_0^*\big) ,
  \label{eq:swap}
\end{equation}
that is, the $a$ amplitudes become the $b$ amplitudes with their two indices
exchanged. Let $\Pi$ be the permutation that exchanges $s=+1$ and $s=-1$. Since
$(-s)(-s')=ss'$, the bond factor in Eq.~\eqref{eq:Tr1} is invariant under
$\Pi$, so conjugation by $\Pi$ acts on $\mathbb{T}$ only through its site
index,
\begin{equation}
  \big[\Pi\,\mathbb{T}^{(b)}\Pi^{-1}\big]_{ss'}=b^*_{-s}\,e^{-i\tau ss'} .
  \label{eq:conj}
\end{equation}
Comparing with Eq.~\eqref{eq:swap},
\begin{equation}
  \begin{split}
    \mathbb{T}^{(a)}(\pi-\phi)&=\Pi\,\mathbb{T}^{(b)}(\phi)\,\Pi^{-1},\\
    \mathbb{T}^{(b)}(\pi-\phi)&=\Pi\,\mathbb{T}^{(a)}(\phi)\,\Pi^{-1} .
  \end{split}
\end{equation}
A similarity transformation preserves the spectrum, so the reflection exchanges
the two spectral radii in Eq.~\eqref{eq:betainf} and leaves their product, hence
$\beta$, unchanged:
\begin{equation}
  \beta(\phi)=\beta(\pi-\phi) .
  \label{eq:phisym}
\end{equation}
Its two fixed points $\phi=\pi/2$ and $\phi=3\pi/2$ are therefore stationary.
That the maximum lies at one of them does not follow from
Eq.~\eqref{eq:phisym}.
The argument uses only that the bond factor is even under $s\to-s$, so it holds
at every range.

\emph{The two fixed points are gauge copies.}---The second fixed point is a
copy of the first. At $\phi=3\pi/2$ the amplitudes of Eq.~\eqref{eq:amps} are
$(a_0^*,a_1^*)=(c_\theta,\,is_\theta)$, while at $\phi=\pi/2$ and polar angle
$\pi-\theta$ they are $(s_\theta,-ic_\theta)=-i\,(is_\theta,\,c_\theta)$, which
is the same pair with its two indices exchanged, times a constant. The exchange is
conjugation by the permutation $\Pi$ of Eq.~\eqref{eq:conj}, which leaves the
bond factors untouched, and the constant multiplies $\mathbb{T}$ and hence
every eigenvalue by a phase. Both leave $|\lambda_{\max}|$ alone, so
\begin{equation}
  \beta(\theta,3\pi/2)=\beta(\pi-\theta,\pi/2)
  \label{eq:phigauge}
\end{equation}
identically, verified numerically to $5\times10^{-15}$. Maximizing over
$\theta$ at $\phi=\pi/2$ therefore loses nothing that $\phi=3\pi/2$ could
offer, and what remains to be numerically checked is the single statement that the maximum over
$\phi$ is attained at a fixed point of the reflection. A symmetric function
does not have to reach a maximum at its symmetry axis. However, this property has been
verified numerically, a free optimization over both angles returning
$|\phi^*/\pi-1/2|\leqslant9\times10^{-8}$ at every time up to $\tau^*$ and for
every range $r=1$--$16$.

\emph{The branches coincide at $\phi=\pi/2$.}---At this optimal point $e^{\mp i\phi}=\mp i$, and
\begin{equation}
  \begin{split}
    \Tr\mathbb{T}^{(a)}&=\Tr\mathbb{T}^{(b)}=(c_\theta-is_\theta)\,e^{-i\tau} ,\\
    \det\mathbb{T}^{(a)}&=\det\mathbb{T}^{(b)}=-2c_\theta s_\theta\sin2\tau .
  \end{split}
  \label{eq:branchcoincide}
\end{equation}
The two overlaps share a characteristic polynomial, one eigenvalue determines
the density, and
\begin{equation}
  \beta=-1+4\log_2\big|\lambda_{\max}\big| .
  \label{eq:betaphihalf-app}
\end{equation}

\emph{Two variables instead of three.}---At $\phi=\pi/2$ the amplitudes are
$a_0^*=c_\theta$ and $a_1^*=-is_\theta$, so that
\begin{equation}
  \begin{split}
    a_0^*+a_1^*&=c_\theta-is_\theta
      =\cos\tfrac\theta2-i\sin\tfrac\theta2=e^{-i\theta/2} ,\\
    -2i\,a_0^*a_1^*&=-2i\,(c_\theta)(-is_\theta)=-2c_\theta s_\theta=-\sin\theta .
  \end{split}
  \label{eq:trdet2}
\end{equation}
Hence
\begin{equation}
  \Tr\mathbb{T}=e^{-i(\theta/2+\tau)} , \qquad
  \det\mathbb{T}=-\sin\theta\sin2\tau .
\end{equation}
The trace depends on $(\theta,\tau)$ only through $\chi$ and the determinant
only through $D$, so the characteristic polynomial depends on them only
through
\begin{equation}
  \chi=\frac\theta2+\tau , \qquad D=\sin\theta\sin2\tau ,
\end{equation}
and
\begin{equation}
  \lambda_\pm=\tfrac12\Big[e^{-i\chi}\pm\sqrt{e^{-2i\chi}+4D}\,\Big] .
  \label{eq:lampsiD}
\end{equation}

\emph{The locking $\theta=2\tau$.}---Holding $\chi$ fixed ties $\theta$ to
$\tau$ through $\theta=2(\chi-\tau)$. Putting $u=2\tau$, so that
$\theta=2\chi-u$,
\begin{equation}
  D=\sin(2\chi-u)\,\sin u ,
  \label{eq:Dofu}
\end{equation}
whence
\begin{equation}
  \frac{\partial D}{\partial u}=\sin\big(2\chi-2u\big) ,
\end{equation}
which vanishes at $u=\chi$, that is at $\theta=2\tau$, where $D$ attains
$D_{\max}=\sin^2\chi$. Writing
\begin{equation}
  D=\tfrac12\big[\cos(2\chi-2u)-\cos2\chi\big]
  \label{eq:Dident}
\end{equation}
shows that at fixed $\chi$, since $\theta\in[0,\pi]$ confines
$u=2\chi-\theta$ to an interval of length $\pi$ and the argument $2\chi-2u$
therefore covers a full period, the accessible range is the whole interval
\begin{equation}
  D\in\big[-\cos^2\chi,\ \sin^2\chi\big] ,
  \label{eq:Drange}
\end{equation}
the lower endpoint being reached at $u=\chi-\pi/2$, i.e.\ $\theta=2\tau+\pi$ (mod $2\pi$).
Negative $D$ is therefore accessible and cannot be discarded, since for roughly
half of $\chi\in(0,\pi)$ the lower endpoint of Eq.~\eqref{eq:Drange} gives the
larger $|\lambda_{\max}|$.

A further invariance nevertheless removes the negative half,
\begin{align}\label{eq:Dflip}
    \tau\to\tau+\tfrac\pi2\ \ \text{at fixed }\theta   \Longleftrightarrow\ \ (\chi,D)\to(\chi+\tfrac\pi2,\,-D) ,
\end{align}
under which the characteristic polynomial becomes
$\lambda^2+ie^{-i\chi}\lambda+D$. Substituting $\lambda=-i\mu$ turns this into
$-(\mu^2-e^{-i\chi}\mu-D)$, so the roots map as $\mu\mapsto-i\mu$ and
$|\lambda_{\max}|$ is unchanged. (Tracking the two roots by their labels would
require fixing a branch of the square root, which the substitution avoids.) Every
configuration with $D<0$ is thus a copy of one with $D>0$, and we may restrict to
$D\in[0,D_{\max}]$ without loss. (The maps $\tau\to\pi-\tau$ and
$\theta\to\pi-\theta$ do \emph{not} serve here, being symmetries of the
maximized $\beta$, not of $|\lambda_{\max}|$ at fixed $(\theta,\tau)$, where they
change it appreciably.)

We now show that on the interval $0\leqslant D\leqslant D_{\max}$ the modulus of the larger eigenvalue  $|\lambda_{\max}(D)|$ of Eq.~\eqref{eq:lampsiD} never exceeds its value at the upper endpoint, though it might not be a monotone in $D$. In a band around $\chi=\pi/2$ it dips below unity at intermediate $D$. The idea is to draw a circle in the complex $\lambda$ plane, slightly larger than the eigenvalue moduli at both ends of the interval, and to show that both eigenvalues stay inside this circle for every $D$ in between.

At fixed $\chi$, the two eigenvalues are a solution of
\begin{align}
  \lambda^2-e^{-i\chi}\lambda-D=0.
\end{align}
Choose a radius $R$ larger than $|\lambda_{\max}|$ at both endpoints, $D=0$ and $D=D_{\max}$, and rescale $\lambda=Rz$. The rescaled eigenvalues $z_1$ and $z_2$ solve
\begin{equation}
  z^2-az-b=0 ,\qquad a=\frac{e^{-i\chi}}{R} ,\qquad b=\frac{D}{R^2} ,
  \label{eq:diskpoly}
\end{equation}
with $0\leqslant b<1$, since $R^2>D_{\max}$. Both eigenvalues lie inside the circle of radius $R$ when both $z_1$ and $z_2$ lie inside the unit circle. The roots of Eq.~\eqref{eq:diskpoly} obey $z_1+z_2=a$ and $z_1z_2=-b$, which give
\begin{equation}
  a+b\bar a=z_1\big(1-|z_2|^2\big)+z_2\big(1-|z_1|^2\big) .
  \label{eq:diskid}
\end{equation}
Let $|z_1|\geqslant|z_2|$, so that $|z_1||z_2|=b$. If both roots lie inside the unit circle, the triangle inequality applied to Eq.~\eqref{eq:diskid} gives $|a+b\bar a|\leqslant(|z_1|+|z_2|)(1-b)<1-b^2$, where the last step uses $(1-|z_1|)(1-|z_2|)>0$. If $|z_1|\geqslant1$, the reverse triangle inequality gives $|a+b\bar a|\geqslant(|z_1|+|z_2|)(1-b)\geqslant1-b^2$. Both roots therefore lie inside the unit circle exactly when
\begin{equation}
  H(b)\equiv|a+b\bar a|+b^2<1 .
  \label{eq:disktest}
\end{equation}

As $D$ runs from $0$ to $D_{\max}$, the coefficient $a$ stays fixed and $b$ grows linearly from $0$ to $D_{\max}/R^2$. The function $H(b)$ is convex in $b$, because $|a+b\bar a|$ is the modulus of a function linear in $b$ and $b^2$ is convex, so on the interval it lies below the straight line joining its two endpoint values. By the choice of $R$ both endpoint values are below one, hence $H(b)<1$ on the whole interval, and both eigenvalues stay inside the circle of radius $R$ for every $D\in[0,D_{\max}]$. Letting $R$ shrink to the larger of the two endpoint moduli gives
\begin{equation}
  |\lambda_{\max}(D)|\leqslant\max\big\{|\lambda_{\max}(0)|,\,|\lambda_{\max}(D_{\max})|\big\} ,
  \label{eq:diskbound}
\end{equation}
with $|\lambda_{\max}(0)|=1$, since at $D=0$ the eigenvalues are $0$ and $e^{-i\chi}$. On the locked line $|\lambda_{\max}(D_{\max})|\geqslant1$ for every $\chi$, as shown below, so the upper endpoint dominates at every $\chi$.\par

\emph{One variable.}---With $\theta=2\tau$ we have $\chi=2\tau$ and
$D=\sin^22\tau$, so that
\begin{equation}
  \Tr\mathbb{T}=e^{-2i\tau} ,\qquad \det\mathbb{T}=-\sin^22\tau .
  \label{eq:trdet1var}
\end{equation}
The remaining step is to maximize over $\tau$, the only part of the solution requiring an explicit variation. Factor the trace out of Eq.~\eqref{eq:lampsiD}:
\begin{equation}
  \lambda_\pm=\tfrac12e^{-i\chi}\Big[1\pm\sqrt{\zeta}\,\Big] ,\qquad
  \zeta=1+4\sin^2\!\chi\;e^{2i\chi} ,
\end{equation}
so that $|\lambda_{\max}|=\tfrac12\big|1+\sqrt\zeta\big|$, and
\begin{equation}
  \big|\lambda_{\max}\big|^2
  =\tfrac14\Big[1+|\zeta|+2\,\mathrm{Re}\sqrt{\zeta}\,\Big] ,\qquad
  \mathrm{Re}\sqrt\zeta=\sqrt{\tfrac{|\zeta|+\mathrm{Re}\,\zeta}{2}} ,
  \label{eq:lammod}
\end{equation}
the second identity being the standard expression for the real part of a
principal square root. Both terms simplify on writing
\begin{equation}
  X=\sin^2\!\chi ,\qquad
  \cos2\chi=1-2X ,\qquad \sin^22\chi=4X(1-X) .
  \label{eq:Xsub}
\end{equation}
Then
\begin{equation}
  \begin{split}
    |\zeta|^2&=\big(1+4X\cos2\chi\big)^2+\big(4X\sin2\chi\big)^2\\
             &=1+8X\cos2\chi+16X^2\big(\cos^22\chi+\sin^22\chi\big)\\
             &=1+8X(1-2X)+16X^2\ =\ 1+8X ,
  \end{split}
  \label{eq:zetamod}
\end{equation}
the terms of order $X^2$ canceling identically, while
\begin{equation}
  \mathrm{Re}\,\zeta=1+4X-8X^2 .
  \label{eq:rezeta}
\end{equation}
Equation~\eqref{eq:lammod} is an
elementary function of the single variable $X$,
\begin{equation}
  \begin{split}
    \big|\lambda_{\max}\big|^2
      &=\frac14\left[1+W+2\sqrt{\frac{W+1+4X-8X^2}{2}}\,\right],\\
    W&=\sqrt{1+8X} .
  \end{split}
  \label{eq:lamofX}
\end{equation}
Writing $S=\tfrac12(W+1+4X-8X^2)$, the stationarity condition
$\mathrm{d}|\lambda_{\max}|^2/\mathrm{d}X=0$ reads $4\sqrt S=-[2+(2-8X)W]$.
Squaring once and using $W^2=1+8X$ reduces it to $W=16X^2-4X-1$, and squaring
again to $16X^2(16X^2-8X-1)=0$. Squaring can only add roots, so this bounds the
stationary set from above and each candidate must be returned to the unsquared
condition. The root $X=0$ is extraneous, the derivative
$\mathrm{d}|\lambda_{\max}|^2/\mathrm{d}X$ being $2$ there and not zero, and
$(1-\sqrt2)/4$ is negative, while $(1+\sqrt2)/4$ satisfies the unsquared
condition with both sides equal to $2+2\sqrt2$, positive as the equation
requires. The only interior stationary point is therefore
\begin{equation}
  X^*=\sin^22\tau^*=\frac{1+\sqrt2}{4}
  \iff \cos4\tau^*=\frac{1-\sqrt2}{2} ,
  \label{eq:Xstar-app}
\end{equation}
using $\cos4\tau=1-2X$. That this is a maximum, and not only a stationary
point, follows from three facts together: Eq.~\eqref{eq:lamofX} gives
$|\lambda_{\max}|=1$ at both endpoints $X=0$ and $X=1$; $X^*$ is the only
interior stationary point; and $|\lambda_{\max}(X^*)|>1$, as the substitution
below shows.
Substituting $X^*$ into Eq.~\eqref{eq:lamofX},
\begin{equation}
  W=1+\sqrt2 ,\qquad W+1+4X^*-8X^{*2}=\frac{3+2\sqrt2}{2} ,
  \label{eq:atXstar}
\end{equation}
and
\begin{equation}
  \big|\lambda_{\max}\big|^2=\frac{3+2\sqrt2}{4}=\Big(\frac{1+\sqrt2}{2}\Big)^{\!2} ,
\end{equation}
hence $|\lambda_{\max}|=(1+\sqrt2)/2$. The settings and the resulting density
are collected in Sec.~\ref{sec:reduce}.

The optimum is fourfold degenerate in time within $(0,\pi)$. The two generators are
$(\theta,\tau)\to(\theta,\tau+\pi/2)$, which is Eq.~\eqref{eq:Dflip} and leaves
the polar angle untouched, and $(\theta,\tau)\to(\pi-\theta,\pi/2-\tau)$, which moves
both and sends $(\chi,D)\to(\pi-\chi,D)$, so that conjugating the
characteristic polynomial maps its roots as $\lambda\mapsto-\bar\lambda$ and
leaves the moduli alone. Two of the
four images consequently do \emph{not} satisfy the locking $\theta=2\tau$, which
holds at the optimum reached along the route taken here and at its partner, not
at all four.

%=======================================================================
\section{Site-dependent settings at nearest-neighbor coupling}\label{app:sitedep}

Equation~\eqref{eq:betainf} maximizes over settings common to all sites. Here
we write the same quantity without that restriction. At $r=1$ the result is an
identity, valid for any polar angles at $\phi=\pi/2$, in which each site carries one real
number instead of two, and that number acts as a magnetic field.

For a single site in $\ket{+x}$,
\begin{equation}
  \big|\langle\hat U^\dagger\hat\sigma_+\hat U\rangle\big|
  =\tfrac12\sqrt{1-(\vec n\cdot\hat x)^2} ,
  \label{eq:baseline}
\end{equation}
which follows because the axes of $\hat U^\dagger\hat\sigma_x\hat U$, $\hat U^\dagger\hat\sigma_y\hat U$ and $\hat U^\dagger\hat\sigma_z\hat U=\vec n\cdot\hat{\vec\sigma}$ form an orthonormal
frame, so the squared projections of $\hat x$ on the three axes sum to unity.
We work at $\phi=\pi/2$, where $\vec n$ is orthogonal to $\hat x$ in Eq.~\eqref{eq:baseline} and $a^*_0=c_\theta$, $a^*_1=-is_\theta$ in Eq.~\eqref{eq:amps}. There the two
branches are related by $\mathbb{T}^{(b)}=\hat\sigma_x\mathbb{T}^{(a)}\hat\sigma_x$, so the two traces
of Eq.~\eqref{eq:QNexact} have equal modulus. This identity holds at $\phi=\pm\pi/2$ and at no other azimuth, the two values being the pair related by Eq.~\eqref{eq:phigauge}. There
\begin{equation}
  \mathcal{Q}_N=-N+4\log_2\Big|\Tr\prod_{k=1}^{N}\mathbb{T}^{(a)}(\theta_k)\Big| .
  \label{eq:QNplane}
\end{equation}
Replace the polar angle of each site by
\begin{equation}
  \eta=\ln\tan(\theta/2) ,\qquad \theta\in(0,\pi) ,
  \label{eq:etadef}
\end{equation}
which runs over the whole real line, vanishes on the equator, and obeys
$\sin\theta=1/\cosh\eta$. Equation~\eqref{eq:Tr1matrix} then factorizes as
\begin{equation}
  \mathbb{T}^{(a)}(\theta)
  =\frac{e^{-i\pi/4}}{\sqrt{2\cosh\eta}}\;\Lambda_\eta\,\mathbb{K} ,
  \label{eq:Tfactor}
\end{equation}
with
\begin{equation}
  \Lambda_\eta=\begin{pmatrix}e^{-\eta/2}&0\\[2pt]0&e^{+\eta/2}\end{pmatrix},
  \qquad
  \mathbb{K}_{ss'}=e^{is\pi/4}\,e^{-i\tau ss'} .
  \label{eq:LKdef}
\end{equation}
Here $\Lambda_\eta$ is diagonal, real and positive with unit determinant, and
carries the setting. The matrix $\mathbb{K}$ that carries the coupling is the same
at every site, and has all four entries of unit modulus. Taking the product
around the ring,
\begin{equation}
  \Big|\Tr\prod_{k}\mathbb{T}^{(a)}(\theta_k)\Big|
  =2^{-N/2}\prod_{k}\big(\cosh\eta_k\big)^{-1/2}
   \;\Big|\Tr\prod_{k}\Lambda_{\eta_k}\mathbb{K}\Big| ,
  \label{eq:tracereduce}
\end{equation}
and with Eq.~\eqref{eq:QNplane}
\begin{align}\label{eq:Phidef}
  &\frac{\mathcal{Q}_N}{N}=-3+\frac{4}{\ln2}\,\Phi_N ,\\
  &\Phi_N=\frac1N\bigg[\ln\Big|\Tr\prod_{k}\Lambda_{\eta_k}\mathbb{K}\Big|-\frac12\sum_{k}\ln\cosh\eta_k\bigg] .
\end{align}
Two angles per site have become one, and the site enters only through
$\Lambda_{\eta_k}$.

Expanding the trace over the two-valued index returns the sum over
configurations of Eq.~\eqref{eq:pf}, with the site amplitudes written as
exponentials,
\begin{align}\label{eq:isingform}
  \Tr\prod_{k}\Lambda_{\eta_k}\mathbb{K}&=\sum_{\{s\}}\exp\Big(\sum_k h_ks_k-i\tau\sum_ks_ks_{k+1}\Big)\\
  h_k&=-\frac{\eta_k}{2}+\frac{i\pi}{4} .
\end{align}
This is an Ising ring at imaginary coupling in a field that varies from site to
site. The polar angle at site $k$ is the real part of the field there, in the
variable of Eq.~\eqref{eq:etadef}, and the imaginary part is $\pi/4$ at every
site and comes from the choice of plane. Choosing a set of measurements is
choosing a field profile.

For uniform settings the product in Eq.~\eqref{eq:Phidef} is a power of one matrix, $\Phi$ tends to $\ln\rho[\Lambda_\eta\mathbb{K}]-\tfrac12\ln\cosh\eta$, and the maximum over
$\eta$ and $\tau$ sits at $\eta^*=\ln\tan\tau^*$ with
\begin{align}
  \tau^*&=\tfrac14\arccos\!\Big[\tfrac{1-\sqrt2}{2}\Big]=0.1416012\,\pi ,
  \label{eq:taustar}\\
  \theta^*&=2\tau^*=0.2832024\,\pi ,
  \label{eq:lock}
\end{align}
which is the locking $\theta^*=2\tau^*$ of App.~\ref{app:algebra} in the new variable. There
\begin{align}\label{eq:rhoLK}
  \cosh\eta^*=\frac{1}{\sin2\tau^*}=\frac{2}{\sqrt{1+\sqrt2}},\ \
  \rho\big[\Lambda_{\eta^*}\mathbb{K}\big]=\big(1+\sqrt2\big)^{3/4},
\end{align}
so that $\Phi^*=\ln\big[(1+\sqrt2)/\sqrt2\big]$ and
Eq.~\eqref{eq:Phidef} returns
\begin{equation}
  \beta_{r=1}\ \geqslant\ \beta_{\rm unif}\ =\
  4\log_2\big(1+\sqrt2\big)-5=0.0862132\ldots
  \label{eq:betaexact-app}
\end{equation}
Since
$\Lambda_{\eta^*}\mathbb{K}$ and $\mathbb{T}$ differ by a scalar, their
eigenvalue ratios agree, and the value $\sqrt2-1$ is the one behind
Eq.~\eqref{eq:xi}.

Only the collapse of the two branches needs the plane. At any azimuth the same
steps give Eq.~\eqref{eq:Tfactor} with the prefactor $e^{-i\phi/2}$ and
$\mathbb{K}_{ss'}=e^{is\phi/2}e^{-i\tau ss'}$, so the field of
Eq.~\eqref{eq:isingform} reads $h_k=-\eta_k/2+i\phi/2$ and the value $\pi/4$
above is $\phi/2$ at $\phi=\pi/2$. Away from that azimuth the two branches give
two different partition functions and Eq.~\eqref{eq:QNplane} no longer holds.

The identity does not settle whether a nonuniform profile can raise $\Phi_N$, but
it says where such a gain would have to come from. The second term of
Eq.~\eqref{eq:Phidef} is the normalization of the measurement. It is the same
concave function at every site and is largest when every $\eta_k$ vanishes, so
on its own it favors a uniform profile. Only the matrix product can do
otherwise, and the searches of Sec.~\ref{sec:obc} found none that does.

%=======================================================================
\section{Finite-size certificates at the computed ranges}\label{app:certify}

Section~\ref{sec:results} obtains $\beta(r)$ by maximizing Eq.~\eqref{eq:betainf} numerically, hence the statement that $\beta>0$ is attainable
at every computed range rests on that maximization. At $r=1$ the closed form of Sec.~\ref{sec:reduce} settles the question outright. For $r>1$ the following reduces it to a finite computation.

For any square matrix and any $n$ the trace of the $n$-th power is bounded by the spectral radius, $|\Tr\mathbb{T}^{n}|=|\sum_i\lambda_i^{n}|\leqslant2^{r}\rho[\mathbb{T}]^{n}$, so that
\begin{equation}
  \rho[\mathbb{T}]\ \geqslant\ \big(|\Tr\mathbb{T}^{n}|\,2^{-r}\big)^{1/n} .
  \label{eq:rhobound}
\end{equation}
Inserting this for both branches in Eq.~\eqref{eq:betainf} and recognizing the two traces through Eq.~\eqref{eq:QNexact}, which is the exact correlator of a
ring of $n$ spins at the same settings, the $n$-dependent terms collect into
\begin{equation}
  \beta\ \geqslant\ \beta_{\rm unif}\ \geqslant\ \frac{\mathcal{Q}_n-4r}{n} ,
  \label{eq:certify}
\end{equation}
valid for every $n>2r$ and at any settings. Neither side involves a limit, and the right-hand side involves no maximization either, since $\mathcal{Q}_n$
is a finite sum of trigonometric factors evaluated once at the listed settings. A single $n$ at which it is positive
therefore certifies $\beta(r)>0$; the search that produced the settings enters only as the means of guessing a good $n$.

The settings are listed with the result, so that the computation can be
repeated without any search. Evaluated at $\phi=\pi/2$ in sixty-digit
arithmetic, with $\Tr\mathbb{T}^{n}$ formed by matrix multiplication, so no
spectrum is computed:
\begin{center}
\begin{tabular}{|c|c| c| c| c| c|}
\hline\hline
$r$ & $\tau$ & $\theta$ & $n$ & $\mathcal{Q}_n$ & $(\mathcal{Q}_n-4r)/n$ \\
\hline
1 &\ \  0.444853 &\ \  0.889707\ \  &\ 47\ &\ \  $+4.052$  & $+0.0011$ \\
2 &\ \  0.302883 &\ \  1.049228\ \  &\ 26\ &\ \  $+8.286$  & $+0.0110$ \\
3 &\ \  0.234330 &\ \  1.107607\ \  &\ 29\ &\ \  $+12.247$ & $+0.0085$ \\
4 &\ \  0.197071 &\ \  1.148762\ \  &\  33\ &\ \  $+16.239$ & $+0.0073$ \\
5 &\ \  0.173096 &\ \  1.179520\ \  &\  42\ &\ \  $+22.824$ & $+0.0672$ \\
6 &\ \  0.155992 &\ \  1.203547\ \  &\  45\ &\ \  $+26.251$ & $+0.0500$ \\
7 &\ \  0.143752 &\ \  1.224281\ \  &\  55\ &\ \  $+33.845$ & $+0.1063$ \\
8 &\ \  0.131809 &\ \  1.238812\ \  &\  56\ &\ \  $+35.945$ & $+0.0704$ \\
9 &\ \  0.123842 &\ \  1.253309\ \  &\  60\ &\ \  $+39.848$ & $+0.0641$ \\
\hline\hline
\end{tabular}
\end{center}
The bound is not tight, since it discards the subleading spectrum and requires
$n>4r/\beta(r)$ before it can be positive at all, but it is obtained without a
maximization. The same computation in double precision reaches $r=10$ at
$n=59$.

%=======================================================================
\section{The fixed basis at nearest-neighbor coupling}\label{app:xbasis}

The comparison between the optimal and fixed settings, presented in Fig.~\ref{fig:beta}(b) can be carried out analytically at
$r=1$, without recourse to numerics. Setting $\theta=\pi/2$ and $\phi=0$ in Eq.~\eqref{eq:amps} gives $a_0^*=a_1^*=1/\sqrt2$ and $b_0^*=-b_1^*=-1/\sqrt2$,
so that the two transfer matrices of Eq.~\eqref{eq:Tr1matrix} have spectral radii
\begin{equation}
  \rho\big[\mathbb{T}^{(a)}\big]=\sqrt2\,\cos\tau ,
  \qquad
  \rho\big[\mathbb{T}^{(b)}\big]=\sqrt{|\sin2\tau|} ,
  \label{eq:rhox}
\end{equation}
for $\tau<\pi/4$; the restriction is needed only for $\rho[\mathbb{T}^{(a)}]$.

\emph{A parity rule.}---In this basis the second overlap vanishes identically at odd $N$, at every range and under either boundary condition. The global spin
flip $\hat F=\prod_k\hat\sigma_x^{(k)}$ leaves $E_{\vec s}$ of Eq.~\eqref{eq:psit} invariant, since $(-s_k)(-s_l)=s_ks_l$, and
fixes $\ket{+x}^{\otimes N}$, so $\hat F\ket{\psi(\tau)}=\ket{\psi(\tau)}$ at all times. At $\theta=\pi/2$, $\phi=0$ the state $\ket{U^{(1)}}=-\ket{-x}$ is an
eigenvector of $\hat\sigma_x$ with eigenvalue $-1$, whence $\hat F\ket{U_1^{\otimes}}=(-1)^N\ket{U_1^{\otimes}}$ and
\begin{equation}
  \braket{U_1^{\otimes}}{\psi(\tau)}=\bra{U_1^{\otimes}}\hat F^\dagger\hat F\ket{\psi(\tau)}=(-1)^N\braket{U_1^{\otimes}}{\psi(\tau)} ,
  \label{eq:parity}
\end{equation}
which forces the overlap to zero whenever $N$ is odd. The argument uses no
property of the boundary, $E_{\vec s}$ being flip invariant for open and
periodic couplings alike, so the cancellation is a property of the settings.

In terms of the transfer-matrix elements the flip acts on windows as the permutation
$F:\sigma\to-\sigma$, which leaves the bond weights of
Eq.~\eqref{eq:Tgeneral} untouched while $b^*_{-s_1}=-b^*_{s_1}$, so that
$F^{-1}\mathbb{T}^{(b)}F=-\mathbb{T}^{(b)}$ at every range: the spectrum of
$\mathbb{T}^{(b)}$ is symmetric under $\lambda\to-\lambda$, the non-degeneracy
proviso of Sec.~\ref{sec:obc} fails, and $\Tr[(\mathbb{T}^{(b)})^N]$ vanishes at
odd $N$. At $r=1$, where the window holds one spin, this reduces to the
statement that the traceless $2\times2$ matrix $\mathbb{T}^{(b)}$ has
eigenvalues $\pm\lambda$; then $(\mathbb{T}^{(b)})^{N-1}$ is proportional to the
identity at odd $N$ while $v_L^{\!\top}v_R=b^*_0+b^*_1=0$, so
Eq.~\eqref{eq:obc} vanishes as well. (A vanishing trace alone would not settle
the higher powers once $r>1$.) The density below is therefore read along even
$N$, where the two eigenvalues give
$|\Tr[(\mathbb{T}^{(b)})^N]|$$=2\rho[\mathbb{T}^{(b)}]^N$ exactly and
Eq.~\eqref{eq:betainf} applies unchanged. At the optimized settings of
Sec.~\ref{sec:reduce} the trace is $e^{-i(\theta/2+\tau)}$, which does not
vanish, and no cancellation occurs.

Substituting in Eq.~\eqref{eq:betainf} with $\sin2\tau=2\sin\tau\cos\tau$ gives
\begin{equation}
  \beta_x=1+\log_2\big(\sin\tau\,\cos^3\!\tau\big) ,
  \label{eq:betax}
\end{equation}
which is maximal, within the range $\tau<\pi/4$ where
Eq.~\eqref{eq:rhox} applies, at $\tau=\pi/6$. Above $\pi/4$ the two
eigenvalues of $\mathbb{T}^{(a)}$ exchange dominance and $\beta_x$ is the mirror
image $\beta_x(\pi/2-\tau)$, so nothing is lost by the restriction. At the
maximum
\begin{equation}
  \beta_x\big|_{r=1}=\tfrac32\log_23-3=-0.6225562\ldots
  \label{eq:betaxval}
\end{equation}
Equation~\eqref{eq:betax} is the density of the closed form
$\Enq=\sin^N\!\tau\,\cos^{3N-4}\!\tau$ obtained in
Ref.~\cite{Plodzien2023short} for an open chain at even $N$, whose exponent per site tends to
Eq.~\eqref{eq:betax} as $N\to\infty$ along that sequence. The transfer matrix therefore reproduces
that result analytically, at every $\tau$ and not only at the optimum, by a
route independent of the one used there. The two curves of
Fig.~\ref{fig:beta}(b) consequently differ by the measurement basis alone, and
not by the method used to evaluate them.

\section{Derivation of the critical time}\label{app.critic}

The $1/r$ scaling of the critical time, discussed in Sec.~\ref{sec.crit} follows from the short-time behavior of $\beta$.
At site-independent settings, the first overlap of Eq.~\eqref{eq:pf} is
\begin{equation}
  2^{\frac N2}\braket{U_0^{\otimes}}{\psi}=\sum_{\vec s}\Big(\prod_{i=1}^Na^*_{s_i}\Big)e^{-i\tau E_{\vec s}} ,
  \label{eq:critsum}
\end{equation}
with the Ising energy $E_{\vec s}$ of Eq.~\eqref{eq:psit}. At $\tau=0$ it factorizes over the sites into $(a^*_{+1}+a^*_{-1})^N$. We therefore introduce the normalized complex weights
\begin{equation}
  q_s=\frac{a^*_s}{a^*_{+1}+a^*_{-1}} ,\qquad q_{+1}+q_{-1}=1 ,
  \label{eq:critq}
\end{equation}
and the average $\langle f\rangle=\sum_{\vec s}\big(\prod_iq_{s_i}\big)f(\vec s)$. Inserting $a^*_{s_i}=(a^*_{+1}+a^*_{-1})\,q_{s_i}$ at every site of Eq.~\eqref{eq:critsum} gives
\begin{equation}
  2^{\frac N2}\braket{U_0^{\otimes}}{\psi}=\big(a^*_{+1}+a^*_{-1}\big)^N\big\langle e^{-i\tau E_{\vec s}}\big\rangle .
  \label{eq:critavg}
\end{equation}
The density contains the logarithm of the modulus of this overlap. Expanding the exponential and averaging term by term,
\begin{equation}
  \big\langle e^{-i\tau E_{\vec s}}\big\rangle=1-i\tau\langle E_{\vec s}\rangle-\frac{\tau^2}2\langle E_{\vec s}^2\rangle+O(\tau^3) ,
  \label{eq:critexp}
\end{equation}
and using $\ln(1+\epsilon)=\epsilon-\frac12\epsilon^2+\dots$, the logarithm is
\begin{equation}
  \begin{split}\ln\big\langle e^{-i\tau E_{\vec s}}\big\rangle&=-i\tau\kappa_1-\frac{\tau^2}2\kappa_2+O(\tau^3) ,\\
  \kappa_1&=\langle E_{\vec s}\rangle ,\qquad\kappa_2=\langle E_{\vec s}^2\rangle-\langle E_{\vec s}\rangle^2 .\end{split}
  \label{eq:critcum}
\end{equation}
The coefficient of $(-i\tau)^n/n!$ in this series is the $n$-th cumulant $\kappa_n$ of the energy.

At $\phi=\pi/2$ the amplitudes are $a^*_{+1}=\cos\frac\theta2$ and $a^*_{-1}=-i\sin\frac\theta2$, and the second overlap has the two exchanged. In both overlaps $a^*_{+1}+a^*_{-1}=e^{-i\theta/2}$ has unit modulus, so the prefactor of Eq.~\eqref{eq:critavg} drops out of the modulus. The mean spin of the first overlap is
\begin{equation}
  \langle s\rangle=q_{+1}-q_{-1}=\frac{\cos\frac\theta2+i\sin\frac\theta2}{\cos\frac\theta2-i\sin\frac\theta2}=e^{i\theta} ,
  \label{eq:critmean}
\end{equation}
and that of the second is $-e^{i\theta}$. The weights factorize over the sites, so every bond has $\langle s_is_j\rangle=\langle s\rangle^2=e^{2i\theta}$ in both overlaps. A ring with $N>2r$ has $Nr$ bonds, hence $\kappa_1=Nr\,e^{2i\theta}$, and
\begin{equation}
  \begin{split}\ln\big|2^{\frac N2}\braket{U_{0,1}^{\otimes}}{\psi}\big|&={\rm Re}\big(-i\tau\kappa_1\big)+O(\tau^2)\\&=\tau Nr\sin2\theta+O(\tau^2) .\end{split}
  \label{eq:critln}
\end{equation}
By Eqs.~\eqref{eq:tracePBC} and~\eqref{eq:QNexact}, $\mathcal{Q}_N=-N+\frac2{\ln2}$ times the sum of the two logarithms, which gives
\begin{equation}
  \beta(\tau)=-1+\frac{4}{\ln2}\,r\sin2\theta\;\tau+O(\tau^2) .
  \label{eq:critrate}
\end{equation}

The second cumulant is a sum over pairs of bonds. With $m=\langle s\rangle$, a bond paired with itself contributes $1-m^4$, two bonds sharing one site contribute $m^2-m^4$, and bonds without a common site contribute zero. There are $Nr$ bonds and $N\,2r(2r-1)$ ordered pairs sharing one site, so that
\begin{equation}
  \kappa_2=Nr\,(1-m^4)+2Nr(2r-1)(m^2-m^4) .
  \label{eq:critk2}
\end{equation}
At large $r$ it grows as $Nr^2$, and in general $\kappa_n$ is at most of order $Nr^n$, since only clusters of bonds connected through common sites contribute. The expansion of $\beta$ is therefore an expansion in $r\tau$.\par

Its consequences for $\tau_c$ are discussed in Sec.~\ref{sec.crit}.

%=======================================================================

\section{Mean-field limit and the asymptotic critical time}\label{app:kac}

In this appendix we derive the asymptotic critical time of Eq.~\eqref{eq:kacgc} in  the limit of a long-range chain at a fixed coupling per spin. The density $\beta$ follows from the two overlaps of Eq.~\eqref{eq:factor}. By Eq.~\eqref{eq:pf} the first one is a sum over all $2^N$ spin configurations,
\begin{equation}
  2^{\frac N2}\braket{U_0^{\otimes}}{\psi}=\sum_{\vec s}\Big(\prod_ia^*_{s_i}\Big)e^{-i\tau E_{\vec s}} ,
  \label{eq:kacsum}
\end{equation}
in which every configuration carries a complex weight, the product of the one-body weights $a^*_{s_i}$ set by the measurement and the phase $e^{-i\tau E_{\vec s}}$ set by the interaction. Such a sum can be evaluated when the phase depends on a configuration only through its magnetization, as on the complete graph of App.~\ref{app:alltoall}. A long-range chain approaches this situation, and we evaluate Eq.~\eqref{eq:kacsum} in the limit $r\to\infty$ at a fixed coupling per spin, $g\equiv r\tau$, a limit introduced for long-range classical spin models~\cite{Kac1963,Lebowitz1966}. In this limit $\beta$ depends on $\tau$ and $r$ only through $g$, and $r\tau_c$ tends to a constant $g_c$.

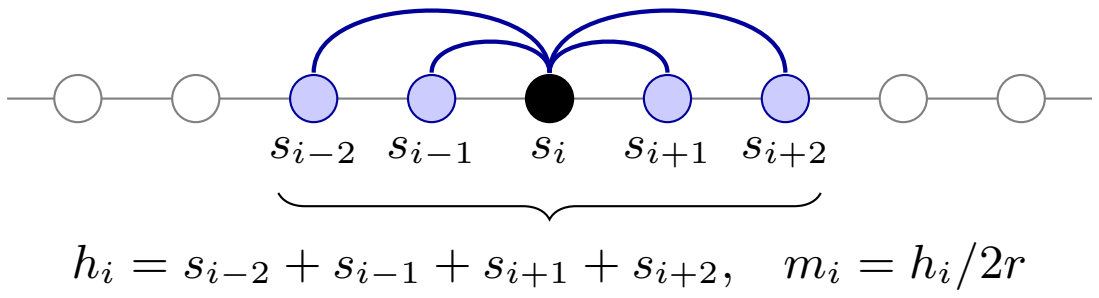
\begin{figure}[t]
  \centering
  \begin{tikzpicture}[x=0.78cm,y=0.78cm,every node/.style={font=\small}]
    \foreach \k in {-2,-1,1,2}{\draw[blue!60!black,thick] (0,0.22) to[out=90,in=90,looseness=0.9] (\k,0.22);}
    \draw[gray] (-4.6,0) -- (4.6,0);
    \foreach \k in {-4,-3,3,4}{\filldraw[fill=white,draw=gray] (\k,0) circle (0.2);}
    \foreach \k in {-2,-1,1,2}{\filldraw[fill=blue!20,draw=blue!60!black] (\k,0) circle (0.2);}
    \filldraw[fill=black] (0,0) circle (0.2);
    \node[below=4pt] at (0,0) {$s_i$};
    \node[below=4pt] at (-2,0) {$s_{i-2}$}; \node[below=4pt] at (-1,0) {$s_{i-1}$};
    \node[below=4pt] at (1,0) {$s_{i+1}$};  \node[below=4pt] at (2,0) {$s_{i+2}$};
    \draw[decorate,decoration={brace,mirror,amplitude=5pt}] (-2.3,-0.8) -- (2.3,-0.8)
      node[midway,below=6pt] {$h_i=s_{i-2}+s_{i-1}+s_{i+1}+s_{i+2}$,\quad $m_i=h_i/2r$};
  \end{tikzpicture}
  \caption{Neighborhood of site $i$ at $r=2$. The spin $s_i$ (black) is coupled by bonds (arcs) to its $2r$ neighbors (shaded), whose sum is $h_i$ and mean $m_i$, Eq.~\eqref{eq:kach}. The neighborhoods of different sites overlap and contain different spins. The approximation of this appendix replaces $m_i$ at every site by the magnetization $\mu$ of the whole chain.}
  \label{fig:neighborhood}
\end{figure}

With the sum $h_i$ and the mean $m_i$ of the spins of the $2r$ neighbors of site $i$ (Fig.~\ref{fig:neighborhood}),
\begin{equation}
  h_i=\sum_{0<|d|\leqslant r}s_{i+d} ,\qquad m_i=\frac{h_i}{2r} ,
  \label{eq:kach}
\end{equation}
counting every bond from both of its ends gives the exact expression for the energy
\begin{equation}
  E_{\vec s}=\frac12\sum_is_ih_i=r\sum_is_im_i .
  \label{eq:kacE}
\end{equation}

Each neighborhood mean $m_i$ averages $2r$ spins and changes by at most $2/r$ between neighboring sites, so at large $r$ it varies slowly along the chain. We now approximate the neighborhood mean $m_i$ of every site by one common value, the magnetization of the whole chain,
\begin{equation}
  m_i\ \to\ \mu=\frac1N\sum_{i=1}^Ns_i .
  \label{eq:kacmudef}
\end{equation}
The approximation neglects configurations whose neighborhood mean varies along the chain, for example two domains of opposite magnetization, which have $\mu=0$ although $|m_i|=1$ deep inside each domain. For a classical partition function, in which every configuration carries a positive Boltzmann weight $e^{-E_{\vec s}/T}$, this replacement becomes exact as $r\to\infty$~\cite{Kac1963,Lebowitz1966}. The weights of Eq.~\eqref{eq:kacsum} are complex, so this result does not apply, and here the replacement is an assumption, tested against the transfer matrix at the end of this Appendix. With Eq.~\eqref{eq:kacmudef}, the phase of every configuration in Eq.~\eqref{eq:kacsum} depends only on its magnetization,
\begin{equation}
  \tau E_{\vec s}=gN\mu^2 ,
  \label{eq:kacphase}
\end{equation}
which is the phase of the complete graph with $2g/N$ per pair, up to a constant. At the azimuth $\phi=\pi/2$, stationary at every range and optimal up to $r=16$ (App.~\ref{app:algebra}), the one-body weights of Eq.~\eqref{eq:amps} are $a^*_{+1}=\cos\frac\theta2$ and $a^*_{-1}=-i\sin\frac\theta2$, and Eq.~\eqref{eq:kacsum} becomes
\begin{equation}
  2^{\frac N2}\braket{U_0^{\otimes}}{\psi}\simeq\sum_{\vec s}\Big(\prod_ia^*_{s_i}\Big)e^{-igN\mu^2} .
  \label{eq:kacmu}
\end{equation}

To decouple the spins, which the square $\mu^2$ in the phase couples, we use the Gaussian integral
\begin{equation}
  \int\!dx\;e^{-Ax^2+Bx}=\sqrt{\frac\pi A}\;e^{B^2/4A} .
  \label{eq:kacgaussint}
\end{equation}
With $A=-igN$ and $B=-2igN\mu$, and along the real axis rotated by a small positive angle, on which the integrand decays, it replaces the square by a term linear in $\mu$,
\begin{equation}
  e^{-igN\mu^2}=\sqrt{\frac{gN}{i\pi}}\int\!dx\;e^{igNx^2-2igNx\mu} .
  \label{eq:kacgauss}
\end{equation} Inserting it into Eq.~\eqref{eq:kacmu} and exchanging the sum and the integral gives
\begin{equation}
  2^{\frac N2}\braket{U_0^{\otimes}}{\psi}\simeq\sqrt{\frac{gN}{i\pi}}\int\!dx\;e^{igNx^2}\sum_{\vec s}\prod_ia^*_{s_i}e^{-2igx\,s_i} ,
  \label{eq:kacinsert}
\end{equation}
because $N\mu=\sum_is_i$ turns $e^{-2igNx\mu}$ into a product of single-spin factors $e^{-2igx\,s_i}$, so the spins no longer interact and the sum over configurations is the $N$-th power of the single-spin sum,
\begin{equation}
  \sum_{\vec s}\prod_ia^*_{s_i}e^{-2igx\,s_i}=\big(a^*_{+1}e^{-2igx}+a^*_{-1}e^{2igx}\big)^N .
  \label{eq:kacfactor}
\end{equation}
The overlap thus becomes an integral of one function of $x$ raised to the power $N$,
\begin{align}
  2^{\frac N2}\braket{U_0^{\otimes}}{\psi}&\simeq\sqrt{\frac{gN}{i\pi}}\int\!dx\;e^{NF(x)} ,\nonumber\\
  F(x)&=igx^2+\ln\big(a^*_{+1}e^{-2igx}+a^*_{-1}e^{2igx}\big) .
  \label{eq:kacF}
\end{align}

For large $N$ the integral in Eq.~\eqref{eq:kacF} is dominated by the vicinity of a stationary point $x^*$ of $F$~\cite{Debye1909,BenderOrszag1999}. The condition $F'(x^*)=0$ reads
\begin{equation}
  x^*=\frac{a^*_{+1}e^{-2igx^*}-a^*_{-1}e^{2igx^*}}{a^*_{+1}e^{-2igx^*}+a^*_{-1}e^{2igx^*}} ,
  \label{eq:kacself}
\end{equation}
so $x^*$ is the mean spin under the single-spin weights $a^*_se^{-2igx^*s}$, that is, in the imaginary field $-2igx^*$ created by the neighbors. It inherits its complex-number form from the weights. With $m(x)$ the right-hand side of Eq.~\eqref{eq:kacself}, $F'(x)=2ig\,[x-m(x)]$ and $m'(x)=-2ig\,[1-m(x)^2]$, so that
\begin{equation}
  F''(x^*)=2ig\,\big[1+2ig\,(1-x^{*2})\big] .
  \label{eq:kacF2}
\end{equation}
Since $F$ is complex, we evaluate the integral by steepest descent. Near the saddle
\begin{equation}
  F(x)=F(x^*)+\tfrac12F''(x^*)\,(x-x^*)^2+O\big((x-x^*)^3\big) ,
  \label{eq:kactaylor}
\end{equation}
and on the line $x=x^*+t\,e^{i\omega}$ with real $t$, writing $\alpha=\arg F''(x^*)$,
\begin{equation}
  F(x)-F(x^*)\simeq\tfrac12|F''(x^*)|\,e^{i(\alpha+2\omega)}\,t^2 .
  \label{eq:kacline}
\end{equation}
For the direction
\begin{equation}
  \omega=\tfrac12\big(\pi-\alpha\big)
  \label{eq:kacomega}
\end{equation}
the exponent decreases as $-\frac12N|F''(x^*)|\,t^2$ without oscillating. Since the integrand is analytic, the integration path can be rotated onto this line, and with $dx=e^{i\omega}dt$ the Gaussian integral gives
\begin{equation}
  \begin{split}\int\!dx\;e^{NF(x)}&\simeq e^{NF(x^*)}\,e^{i\omega}\!\int\!dt\;e^{-\frac N2|F''(x^*)|\,t^2}\\&=e^{NF(x^*)}\sqrt{\frac{2\pi}{-NF''(x^*)}} ,\end{split}
  \label{eq:kacsteep}
\end{equation}
where the last step uses $-F''(x^*)=|F''(x^*)|\,e^{-2i\omega}$. With the prefactor of Eq.~\eqref{eq:kacF},
\begin{equation}
  2^{\frac N2}\braket{U_0^{\otimes}}{\psi}\simeq\sqrt{\frac{2g}{-iF''(x^*)}}\;e^{NF(x^*)}\,\big[1+O(N^{-1})\big] ,
  \label{eq:kacsaddle}
\end{equation}
which depends on $N$ only through $e^{NF(x^*)}$, so the logarithm of the overlap per spin tends to ${\rm Re}\,F(x^*)$ with corrections of order $1/N$.

The value $F(x^*)$ can also be directly obtained from the configurations. Each configuration in Eq.~\eqref{eq:kacmu} contributes the product of the amplitudes, which comes from the measurement and is the only place where the settings enter, and the phase, which comes from the interaction. Both depend on the configuration only through the numbers $n_\pm=N(1\pm\mu)/2$ of up and down spins, so the $\binom N{n_+}$ configurations with the same magnetization contribute identical terms. Grouping them writes the right-hand side of Eq.~\eqref{eq:kacmu} exactly as a sum of $N+1$ terms,
\begin{equation}
  \begin{split}S_N&\equiv\sum_{\vec s}\Big(\prod_ia^*_{s_i}\Big)e^{-igN\mu^2}\\&=\sum_{k=0}^N\binom Nk(a^*_{+1})^k(a^*_{-1})^{N-k}e^{-ig(2k-N)^2/N} ,\end{split}
  \label{eq:kacexact}
\end{equation}
where $k=n_+$ and $\mu=(2k-N)/N$. By Stirling's formula, $\ln n!\simeq n\ln n-n$, the logarithm of one term divided by $N$ is, with $p_\pm=(1\pm\mu)/2$,
\begin{equation}
  \begin{split}G(\mu)={}&-p_+\ln p_+-p_-\ln p_-\\&+p_+\ln a^*_{+1}+p_-\ln a^*_{-1}-ig\mu^2 .\end{split}
  \label{eq:kacG}
\end{equation}
The first two terms are the logarithm of the number of configurations per spin, the entropy at fixed magnetization, the next two the logarithm of the product of amplitudes per spin, and the last is the phase. The number of configurations is largest at $\mu=0$, while the amplitudes and the phase favor other magnetizations and make the terms partly cancel. With $dp_\pm/d\mu=\pm\frac12$ the stationarity condition of $G$ reads
\begin{equation}
  \begin{split}G'(\mu)&=\tfrac12\ln\frac{p_-}{p_+}+\tfrac12\ln\frac{a^*_{+1}}{a^*_{-1}}-2ig\mu=0\\&\Longleftrightarrow\quad\frac{1+\mu}{1-\mu}=\frac{a^*_{+1}}{a^*_{-1}}\,e^{-4ig\mu} ,\end{split}
  \label{eq:kacGprime}
\end{equation}
and solving for $\mu$ returns Eq.~\eqref{eq:kacself}, so the stationary point of $G$ is $\mu^*=x^*$. To compare the values $G(x^*)$ and $F(x^*)$, consider a single spin with weights $a^*_{\pm1}$ in the field $y=-2igx^*$, with the partition function and the fractions of up and down
\begin{equation}
  z=a^*_{+1}e^{y}+a^*_{-1}e^{-y} ,\qquad p_\pm=\frac{a^*_{\pm1}e^{\pm y}}{z} ,
  \label{eq:kacz}
\end{equation}
and by Eq.~\eqref{eq:kacself} its mean spin is $p_+-p_-=x^*$, so these $p_\pm$ are those of Eq.~\eqref{eq:kacG} at $\mu=x^*$. Multiplying $\ln p_\pm=\ln a^*_{\pm1}\pm y-\ln z$ by $p_\pm$ and adding the two gives
\begin{equation}
  \begin{split}\ln z={}&-p_+\ln p_+-p_-\ln p_-\\&+p_+\ln a^*_{+1}+p_-\ln a^*_{-1}+y\,(p_+-p_-) .\end{split}
  \label{eq:kacident}
\end{equation}
On the right-hand side of Eq.~\eqref{eq:kacident}, all terms except the last are the terms of $G(x^*)$ in Eq.~\eqref{eq:kacG} without its phase $-igx^{*2}$, and the last term is $y\,x^*=-2igx^{*2}$. The logarithm in $F(x^*)$ is $\ln z$, so that
\begin{equation}
  \begin{split}F(x^*)&=igx^{*2}+\ln z\\&=igx^{*2}+\big[G(x^*)+igx^{*2}\big]-2igx^{*2}=G(x^*) .\end{split}
  \label{eq:kacFG}
\end{equation}

At $g=0$ the overlap of Eq.~\eqref{eq:kacmu} is $(a^*_{+1}+a^*_{-1})^N$, and Eq.~\eqref{eq:kacself} gives $x^*=e^{i\theta}$ with the exact value $F(x^*)=\ln(a^*_{+1}+a^*_{-1})$. We follow this solution continuously to $g>0$. Since $F'(x^*)=0$, the change of $F(x^*)$ with $g$ is the explicit derivative,
\begin{equation}
  \begin{split}&\frac{dF(x^*)}{dg}=\frac{\partial F}{\partial g}\Big|_{x^*}=-ix^{*2} ,\\&{\rm Re}\,F(x^*)=g\sin2\theta+O(g^2) ,\end{split}
  \label{eq:kacslope}
\end{equation}
which reproduces Eq.~\eqref{eq:rate}. In the second overlap the weights are exchanged, $a^*_s\to a^*_{-s}$, which maps $x^*\to-x^*$ and leaves $F(x^*)$ unchanged, so Eq.~\eqref{eq:QNexact} gives the density~\eqref{eq:betakac}. It vanishes at the coupling $g_c$ of Eq.~\eqref{eq:kacgc}, at $\theta=0.953$.

We evaluate the exact sum $S_N$ of Eq.~\eqref{eq:kacexact} in high-precision arithmetic up to $N=4000$. Its logarithm per spin approaches ${\rm Re}\,F(x^*)$ and its modulus agrees with Eq.~\eqref{eq:kacsaddle}, with deviations decreasing as $1/N$. Along the optimal angle near the onset the continued saddle agrees with $S_N$ at every coupling tested. The uniform magnetization is tested against the transfer matrix, which is exact for any magnetization profile, and its values approach the asymptote with corrections of order $1/r$ [Fig.~\ref{fig:beta}(c)]. A quadratic fit in $1/r$ to $r=8$, $9$ and $10$ gives $\lim_{r\to\infty}r\tau_c\simeq0.26134$.
\par

%=======================================================================
\section{The complete graph at finite temperature}\label{app:alltoall}

The complete graph is not one dimensional and has no window, so the transfer
matrix of Sec.~\ref{sec:window} does not apply. It is nevertheless tractable,
because the bond energy of Eq.~\eqref{eq:psit} collapses onto the
magnetization,
\begin{equation}
  E_{\vec s}=\sum_{k<l}s_ks_l=\frac{m^2-N}{2} ,\qquad m=\sum_k s_k .
  \label{eq:Ecomplete}
\end{equation}
In the two-replica sum the phase depends on the two configurations
only through $(m,m')$, while everything else factorizes over sites into the
pair weight $w(s,s')$ of Eq.~\eqref{eq:pairweight}. Both are fixed by the four
pair occupations $n_{ss'}$, since
\begin{equation}
  \begin{split}
    m&=n_{++}+n_{+-}-n_{-+}-n_{--} ,\\
    m'&=n_{++}-n_{+-}+n_{-+}-n_{--} ,
  \end{split}
  \label{eq:mocc}
\end{equation}
so the $\binom{N}{\{n_{ss'}\}}$ configurations sharing them contribute
identically, and grouping them gives
\begin{equation}
  A=\!\!\sum_{\sum n_{ss'}=N}\!\!\binom{N}{\{n_{ss'}\}}
    \prod_{s,s'}w(s,s')^{\,n_{ss'}}\;
    e^{-i\tau(m^2-m'^2)/2} ,
  \label{eq:Acomplete}
\end{equation}
with $\mathcal{Q}_N=N+\log_2|A|^2$. At site-independent settings this is an exact
resummation of the full $4^N$ double sum, not a truncation, and it costs $O(N^3)$. The thermal state spreads
over every total-spin sector, but the correlator probes only its symmetric
block: $\ket{U_0^{\otimes}}$ and $\ket{U_1^{\otimes}}$ are spin-coherent
states, so $P\ket{U_{0,1}^{\otimes}}=\ket{U_{0,1}^{\otimes}}$ for the projector
$P$ onto that block and hence
$\bra{U_1^{\otimes}}\hat\varrho\ket{U_0^{\otimes}}
=\bra{U_1^{\otimes}}P\hat\rho P\ket{U_0^{\otimes}}$; the resummation is equivalent to working with the
compression $P\hat\rho_0P$ onto that block. Since $\hat H_x$ commutes with $P$,
that compression is the Gibbs operator restricted to the block, but carrying the
full-space partition function, and it must not be renormalized. We have checked
Eq.~\eqref{eq:Acomplete} against the density matrix built explicitly in the
$2^N$ space and evolved with the diagonal propagator, which agree to machine
precision, and at $T=0$ the maximization returns $\mathcal{Q}_N=N-2$ exactly.

For the all-to-all coupling, the critical temperature in the thermodynamic limit $N\to\infty$ can be calculated analytically. To this end, we bound the magnitude of an off-diagonal element of the density matrix
that determines the Bell correlator and show that this value can be reached at even $N$.

Each single-spin factor in Eq.~\eqref{eq:thermal} has the eigenvalues
\begin{equation}
  p_\pm=\frac{1\pm\kappa_T}{2},
\end{equation}
and the corresponding eigenvectors $\ket{\pm x}$. Since the initial state is a tensor product, its eigenvalues are products
of $N$ factors chosen from $p_+$ and $p_-$. The fully polarized states $\ket{\pm x}^{\otimes N}$ have the extreme eigenvalue $p_{\pm}^N$.
Thus, for any state $\ket w$,
\begin{equation}
  p_-^N\leqslant\bra w\hat\varrho(\tau)\ket w\leqslant p_+^N.
  \label{eq:completeexpectationbounds}
\end{equation}
Take any two orthogonal states $\ket u$ and $\ket v$. Their relative phase can be chosen so that $a=\bra u\hat\varrho(\tau)\ket v$ is real and nonnegative, without
changing its modulus. The states
\begin{equation}
  \ket{w_\pm}=\frac{\ket u\pm\ket v}{\sqrt2}
\end{equation}
are normalized. Expanding their expectation values gives
\begin{align}
  &\bra{w_+}\hat\varrho(\tau)\ket{w_+}
   -\bra{w_-}\hat\varrho(\tau)\ket{w_-}\nonumber\\
  &\hspace{1cm}=2\,\mathrm{Re}\bra u\hat\varrho(\tau)\ket v=2a.
\end{align}
By Eq.~\eqref{eq:completeexpectationbounds}, the first expectation value
is at most $p_+^N$ and the second is at least $p_-^N$. Hence
\begin{equation}
  |\bra u\hat\varrho(\tau)\ket v|
  \leqslant\frac{p_+^N-p_-^N}{2}.
  \label{eq:completecoherencebound}
\end{equation}
The Bell correlator is the squared modulus of a matrix element between
orthogonal product states, as shown in Eq.~\eqref{eq:rank1}. Applying
Eq.~\eqref{eq:completecoherencebound} to these states gives
\begin{equation}
  \mathcal E_N^{(\mathcal Q)}\leqslant\frac14(p_+^N-p_-^N)^2
\end{equation}
for every evolution time and every choice of local settings.

To establish the exact maximum, we now identify the local settings and the evolution time for which this maximum can be reached.
Choose even $N$ and the same $x$-basis raising operator $\ketbra{+x}{-x}$ at every site. Their product is
$\ketbra{X_+}{X_-}$, where $\ket{X_\pm}=\ket{\pm x}^{\otimes N}$, so for these settings the correlator is
\begin{equation}
  \mathcal E_{N,x}^{(\mathcal Q)}(\tau)
  =|\bra{X_-}\hat\varrho(\tau)\ket{X_+}|^2.
  \label{eq:completechosenbasis}
\end{equation}
We evaluate this coherence at $\tau=\pi/4$, when the complete-graph
dynamics produces GHZ superpositions from the polarized states. To
calculate its value explicitly, we need the action of the propagator on
$\ket{X_+}$ and $\ket{X_-}$. Equation~\eqref{eq:Ecomplete} gives the
energies in the $z$ basis. We therefore first obtain the propagator from
the phases of the $z$-basis configurations, then apply it to the two
$x$-basis product states.

Consider a configuration $\ket{\vec s}_z$ with $l$ down spins and $N-l$
up spins. Its magnetization is $m=(N-l)-l=N-2l$,
and Eq.~\eqref{eq:Ecomplete} gives its energy as $(m^2-N)/2$.
Its evolution phase at $\tau=\pi/4$ is therefore
\begin{equation}
  e^{-i\pi(m^2-N)/8}=e^{i\pi N/8}e^{-i\pi m^2/8}.
\end{equation}
The factor $e^{i\pi N/8}$ is common to all configurations and contributes
an overall phase. The remaining factor depends on the magnetization.
At even $N$, $m$ is even, so we write $m=2q$ with the integer $q=N/2-l$.
If $q=2k$ is even, then $e^{-i\pi q^2/2}=e^{-i2\pi k^2}=1$.
If $q=2k+1$ is odd, then $q^2=4k(k+1)+1$, and the phase is
$e^{-i2\pi k(k+1)}e^{-i\pi/2}=-i$. Thus
\begin{equation}
  e^{-i\pi m^2/8}=e^{-i\pi q^2/2}
  =\begin{cases}
    1,&q\text{ even},\\
    -i,&q\text{ odd}.
  \end{cases}
\end{equation}
These two cases can be combined using $(-1)^q$, which is $+1$ for even
$q$ and $-1$ for odd $q$:
\begin{equation}
  e^{-i\pi q^2/2}
  =\frac{e^{-i\pi/4}}{\sqrt2}\big[1+i(-1)^q\big].
\end{equation}
To write this phase as an operator, define
$\hat P_z=\bigotimes_{k=1}^N\hat\sigma_z^{(k)}$.
On the configuration with $l$ down spins its eigenvalue is $(-1)^l$.
Thus $\hat P_z$ records the parity of the number of down spins.
Since $q=N/2-l$, we have $(-1)^q=(-1)^{N/2}(-1)^l$.
Replacing $(-1)^l$ by its operator $\hat P_z$ reproduces the evolution
phase on every $z$-basis configuration. This establishes the operator
identity
\begin{equation}
  \hat U(\pi/4)=\frac{e^{i\gamma_N}}{\sqrt2}
  \big(\hat{\mathds1}+i\epsilon_N\hat P_z\big),
  \label{eq:completepropagator}
\end{equation}
where $\epsilon_N=(-1)^{N/2}$ and $\gamma_N=\pi N/8-\pi/4$.

We can now apply this identity to the $x$-basis product states
$\ket{X_\pm}=\ket{\pm x}^{\otimes N}$. Because
$\hat\sigma_z\ket{\pm x}=\ket{\mp x}$, we have
$\hat P_z\ket{X_\pm}=\ket{X_\mp}$, and therefore
\begin{equation}
  \hat U(\pi/4)\ket{X_\pm}
  =\frac{e^{i\gamma_N}}{\sqrt2}
   \big(\ket{X_\pm}+i\epsilon_N\ket{X_\mp}\big).
  \label{eq:completecatthermal}
\end{equation}
At this time the propagator mixes these two states only with each other.
Their initial populations are $p_+^N$ and $p_-^N$, with zero coherence
between them. Define the density-matrix block $\varrho_X(\tau)$ by
$[\varrho_X(\tau)]_{ab}=\bra{X_a}\hat\varrho(\tau)\ket{X_b}$, with
$a,b\in\{+,-\}$ in that order. Its initial value is
$\varrho_X(0)={\rm diag}(p_+^N,p_-^N)$. Evolving this block using
Eq.~\eqref{eq:completecatthermal} gives
\begin{equation}
  \varrho_X(\pi/4)=\frac12\begin{pmatrix}
    p_+^N+p_-^N&-i\epsilon_N(p_+^N-p_-^N)\\
    i\epsilon_N(p_+^N-p_-^N)&p_+^N+p_-^N
  \end{pmatrix}.
  \label{eq:completeevolvedblock}
\end{equation}
The other initial eigenstates cannot contribute to this block, since
$\hat U(\pi/4)$ and its adjoint preserve the span of $\ket{X_+}$ and
$\ket{X_-}$. Reading off its off-diagonal element yields
\begin{equation}
  |\bra{X_-}\hat\varrho(\pi/4)\ket{X_+}|
  =\frac{p_+^N-p_-^N}{2}.
\end{equation}
Uniform raising operators connecting $\ket{-x}$ to $\ket{+x}$ measure
precisely this coherence. They attain Eq.~\eqref{eq:completecoherencebound},
so at every even $N$ the maximum over time and local settings is
\begin{equation}
  \max_{\tau,\mathcal U}\mathcal E_N^{(\mathcal Q)}
  =\frac14\big(p_+^N-p_-^N\big)^2.
  \label{eq:completeEexact}
\end{equation}

Using $\mathcal Q_N=N+\log_2\mathcal E_N^{(\mathcal Q)}$, the optimized
finite-size density becomes
\begin{align}
  \frac{\mathcal Q_N^{\max}}{N}
  ={}&1+2\log_2p_+-\frac2N+\frac2N\log_2\!\left[1-\left(\frac{p_-}{p_+}\right)^N\right].
\end{align}
At fixed $\kappa_T>0$, $p_-/p_+<1$, so the last two terms vanish as
$N\to\infty$ along even sizes. Thus
\begin{equation}
  \beta_{\rm a2a}(T)=1+2\log_2p_+.
  \label{eq:completebetathermalexact}
\end{equation}
The Bell inequality is violated when $\mathcal Q_N>0$, so a positive
thermodynamic density $\beta_{\rm a2a}(T)$ certifies a violation for
sufficiently large $N$. Increasing $T$ reduces the initial polarization
$\kappa_T$ and therefore $p_+=(1+\kappa_T)/2$. The optimized density
$1+2\log_2p_+$ decreases with temperature and crosses zero once.
This crossing defines the critical temperature in the thermodynamic
limit: below it the density is positive, and above it the density is
negative. The threshold condition is consequently
\begin{equation}
  \beta_{\rm a2a}(T_c)=0
  \quad\Longleftrightarrow\quad
  1+2\log_2p_+(T_c)=0.
\end{equation}
Solving gives $\log_2p_+(T_c)=-1/2$, or $p_+(T_c)=1/\sqrt2$.
Since $p_+(T_c)=(1+\kappa_c)/2$, the corresponding polarization is
$\kappa_c=2p_+(T_c)-1=\sqrt2-1$. Finally,
$\kappa_c=\tanh(1/T_c)$ gives
$T_c=1/\operatorname{artanh}(\sqrt2-1)$, as stated in
Eq.~\eqref{eq:completeTcexact} of the main text. The exact value is
$T_c=2.269185314\ldots$. A thermal fully connected chain is studied
from a different angle in Ref.~\cite{Hamza2024}.

The value drawn in
Fig.~\ref{fig:thermal}(a) is more than four times the nearest-neighbor one, so
the complete graph tolerates a less polarized initial state.
Figure~\ref{fig:thermal}(c) shows the density itself against the coupling
phase at $N=8$, with temperatures set by the critical temperature at that $N$
rather than by the thermodynamic value of Eq.~\eqref{eq:completeTcexact}; the curve at $T_c$ touches zero, as it
must.

%=======================================================================
\section{Determinant of the thermal transfer matrix at nearest-neighbor coupling}\label{app:thermaldet}

At $r=1$ the window holds a single pair $(s,s')$, so $\mathbb{M}$ is a $4\times4$ matrix and Eq.~\eqref{eq:M2} reads
\begin{align}
  \mathbb{M}_{(s_1,s'_1),(s_2,s'_2)}=w(s_1,s'_1)\;e^{-i\tau s_1s_2}\;e^{+i\tau s'_1s'_2} .
\end{align}
The two exponentials are the entries of the $2\times2$ matrix $\mathbb{B}_{ss'}=e^{-i\tau ss'}$ and of its complex conjugate, and the weight depends only on the row index. Hence
\begin{align}
  \mathbb{M}=D_w\,\big(\mathbb{B}\otimes\mathbb{B}^*\big) ,\qquad D_w={\rm diag}\big[w(s,s')\big] ,
\end{align}
where $\otimes$ is the tensor (Kronecker) product, with entries
\begin{align}
  \big(\mathbb{B}\otimes\mathbb{B}^*\big)_{(s_1,s'_1),(s_2,s'_2)}=\mathbb{B}_{s_1s_2}\,\mathbb{B}^*_{s'_1s'_2} ,
\end{align}
so that $\mathbb{B}$ acts on the unprimed replica and $\mathbb{B}^*$ on the primed one. Both $D_w$ and $\mathbb{B}\otimes\mathbb{B}^*$ are $4\times4$ matrices, and $D_w(\mathbb{B}\otimes\mathbb{B}^*)$ is their ordinary matrix product; since $D_w$ is diagonal, it simply multiplies row $(s_1,s'_1)$ by $w(s_1,s'_1)$, which reproduces the entries above. With $\det(AB)=\det A\,\det B$,
\begin{align}
  \det\mathbb{M}=\det D_w\;\det\big(\mathbb{B}\otimes\mathbb{B}^*\big) ,
\end{align}
and the two factors are evaluated in turn. (i) The tensor product splits as $A\otimes B=(A\otimes\mathds1)(\mathds1\otimes B)$. For $2\times2$ matrices, $\mathds1\otimes B$ is block diagonal with two copies of $B$, so $\det(\mathds1\otimes B)=(\det B)^2$; and $A\otimes\mathds1$ becomes block diagonal with two copies of $A$ after the same reordering of rows and columns, which leaves the determinant unchanged, so $\det(A\otimes\mathds1)=(\det A)^2$. Hence
\begin{align}
  \det(A\otimes B)=(\det A)^2(\det B)^2 .
\end{align}
With $\det\mathbb{B}=e^{-2i\tau}-e^{+2i\tau}=-2i\sin2\tau$ and $\det\mathbb{B}^*=(\det\mathbb{B})^*$,
\begin{align}
  \det\big(\mathbb{B}\otimes\mathbb{B}^*\big)=(\det\mathbb{B})^2\big[(\det\mathbb{B})^*\big]^2=|\det\mathbb{B}|^4=16\sin^42\tau .
\end{align}
(ii) $D_w$ is diagonal, so $\det D_w$ is the product of its four diagonal entries, the pair weights of Eq.~\eqref{eq:pairweight},
\begin{align}
  \det D_w&=w(+,+)\,w(-,-)\,w(+,-)\,w(-,+)\nonumber\\
  &=\frac1{16}\,\big(b^*_{+1}a_{+1}\big)\big(b^*_{-1}a_{-1}\big)\big(\kappa_Tb^*_{+1}a_{-1}\big)\big(\kappa_Tb^*_{-1}a_{+1}\big)\nonumber\\
  &=\frac{\kappa_T^2}{16}\,\big(b^*_{+1}b^*_{-1}\,a_{+1}a_{-1}\big)^2 ,
\end{align}
the two unequal pairs carrying one factor $\kappa_T$ each and every amplitude appearing twice.
(iii) At $\phi=\pi/2$ Eq.~\eqref{eq:amps} gives $a_{+1}=b^*_{-1}=\cos\frac\theta2$ and $a_{-1}=-b^*_{+1}=i\sin\frac\theta2$, so that
$b^*_{+1}b^*_{-1}a_{+1}a_{-1}=\cos^2\frac\theta2\sin^2\frac\theta2=\frac14\sin^2\theta$ and $\det D_w=\frac{\kappa_T^2}{256}\sin^4\theta$.
Multiplying the results of (i) and (iii) gives Eq.~\eqref{eq:detM}.

%=======================================================================


\end{document}